\documentclass[sigconf]{acmart}
\AtBeginDocument{%
  }

\copyrightyear{2027}
\acmYear{2027}
\setcopyright{cc}
\setcctype{by}
\acmConference[KDD '27]{Proceedings of the 33rd ACM SIGKDD Conference on Knowledge Discovery and Data Mining V.1}{August 01--05, 2027}{San Jose, CA, USA}
\acmBooktitle{Proceedings of the 33rd ACM SIGKDD Conference on Knowledge Discovery and Data Mining V.1 (KDD '27), August 01--05, 2027, San Jose, CA, USA}
\acmDOI{10.1145/3862868.3871532}
\acmISBN{979-8-4007-3134-1/2027/08}
\usepackage{subcaption} 
\usepackage{multirow}
\newtheorem{definition}{Definition}
\usepackage{color} 
\usepackage{tcolorbox}
\usepackage[ruled,vlined]{algorithm2e} % For algorithms
\usepackage{makecell}
\usepackage{enumitem}

\definecolor{brown}{RGB}{139,64,0}
\usepackage{colortbl}
\usepackage{fancyvrb}
\usepackage{array}
\definecolor{highlight1}{RGB}{255, 223, 186} % orange highlight
\definecolor{highlight2}{RGB}{173, 216, 230} % blue highlight

\newcommand{\PlainTitle}{%
    \textsc{FaithProfile-Bench}: Benchmarking Faithfulness in
    LLM-Generated Natural-Language User Profiles for Recommendation%
}

\makeatletter
\patchcmd{\@mkbibcitation}
    {\@title}
    {\PlainTitle}
    {}
    {\PackageWarning{acmart}{Failed to patch ACM citation}}
\makeatother

\usepackage{pifont}
\tcbuselibrary{skins, breakable}
\tcbset{
  graystyle/.style={
    enhanced, breakable,
    colback=gray!10,
    colframe=gray!60,
    colbacktitle=gray!70!black,
    coltitle=white,
    arc=2pt, boxrule=0.8pt,
    fonttitle=\bfseries,
    left=10pt, right=10pt, top=8pt, bottom=8pt,
  },
  orangestyle/.style={
    enhanced, breakable,
    colback=yellow!10,
    colframe=orange!70,
    colbacktitle=orange!80!yellow,
    coltitle=white,
    arc=3pt, boxrule=1.2pt,
    fonttitle=\bfseries,
    attach boxed title to top left={yshift=0pt, xshift=0pt},
    boxed title style={arc=3pt, boxrule=0pt,
      left=6pt, right=6pt, top=4pt, bottom=4pt},
  },
  bluestyle/.style={
    enhanced, breakable,
    colback=blue!5,
    colframe=blue!50,
    colbacktitle=blue!60,
    coltitle=white,
    arc=4pt, boxrule=1pt,
    fonttitle=\bfseries,
  },
}

\begin{document}

\title[FaithProfile-Bench]{%
    \texorpdfstring{%
        \includegraphics[height=1.2em]{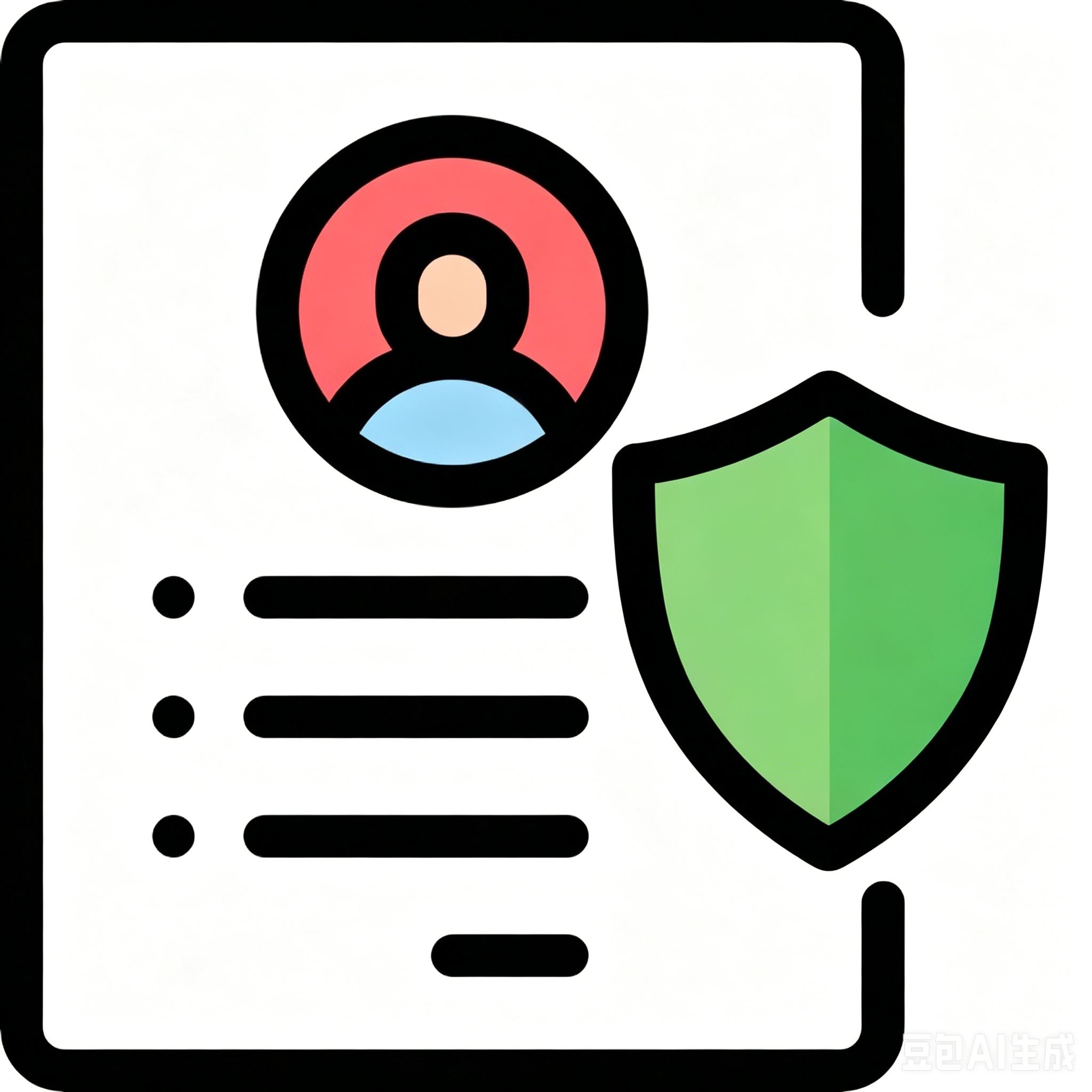}%
        \hspace{0.3em}%
    }{}%
    \PlainTitle
}

\author{Xiao Chen}
\affiliation{%
  \institution{The Hong Kong Polytechnic University}
  \city{Hong Kong}
  \country{China}
}
\email{shawn.chen@connect.polyu.hk} 

\author{Xiangmeng Wang}
\authornote{Corresponding authors.}
\affiliation{
  \institution{The Hong Kong Polytechnic University}
  \city{Hong Kong}
  \country{China}
}
\email{xiangmengpoly.wang@polyu.edu.hk}

\author{Haitao Li}
\authornotemark[1]
\affiliation{
  \institution{LIGHTSPEED}
  \city{Shenzhen}
  \country{China}
}
\email{loganli@lightspeed-studios.com}

\author{Changyi Ma}
\affiliation{
  \institution{The Chinese University of Hong Kong, Shenzhen}
  \city{Shenzhen}
  \country{China}
}
\email{218019033@link.cuhk.edu.cn} 

\author{Hongzhi Yin}
\affiliation{
  \institution{The University of Queensland}
  \city{Brisbane}
  \country{Australia}
}
\email{h.yin1@uq.edu.au}

\author{Qing Li}
\affiliation{
  \institution{The Hong Kong Polytechnic University}
  \city{Hong Kong}
  \country{China}
}
\affiliation{
  \institution{The Hong Kong Polytechnic
  University Shenzhen Research Institute}
  \city{Shenzhen}
  \country{China}
}
\email{csqli@comp.polyu.edu.hk}

\renewcommand{\shortauthors}{Xiao Chen et al.}

\begin{abstract}
  Natural-language user profiles summarize interaction histories in LLM-based recommender systems, but their quality is typically assessed only indirectly through downstream utility, without verifying whether profile claims are supported by user histories or accurately capture the evolution of user interests. To address this gap, we present \textbf{FaithProfile-Bench}, an evidence-grounded benchmark for evaluating profile faithfulness. It includes 1,021 profiles generated by 10 LLMs across three public recommendation datasets, along with claim-level evidence annotations, binary profile-level labels, and a five-category taxonomy covering static errors and temporal distortions. Moreover, the benchmark distinguishes \textit{static descriptive faithfulness} from \textit{dynamic temporal faithfulness}, enabling fine-grained evaluation and diagnosis. Experiments show that representative faithfulness evaluators transfer poorly to this setting, particularly in detecting temporal errors. We therefore introduce \textit{Counterfactual Temporal Faithfulness (CTF)}, a new diagnostic evaluator for temporal faithfulness. CTF compares profiles generated from an original user history and its temporally reversed counterpart, grounding dynamic claims and measuring whether their behavioral ordering changes consistently under the intervention. Overall, FaithProfile-Bench provides a testbed for advancing the faithfulness of natural-language user profiles for recommendation. Our data and code are available at {\url{https://github.com/ShawnChenn/FaithProfileBench}}.

\end{abstract}



% Note: ACM's `teaserfigure` normally appears on page 1 (between author block and body).
% If you want the image to appear on page 2 instead, use a regular wide figure after \maketitle.


\maketitle

% Wide figure: place it here as a float so the Introduction can start on page 1,
% while the figure naturally goes to the top of page 2.
\begin{figure*}[t]
    \centering
    \includegraphics[width=\textwidth, height=0.33\textwidth, keepaspectratio]{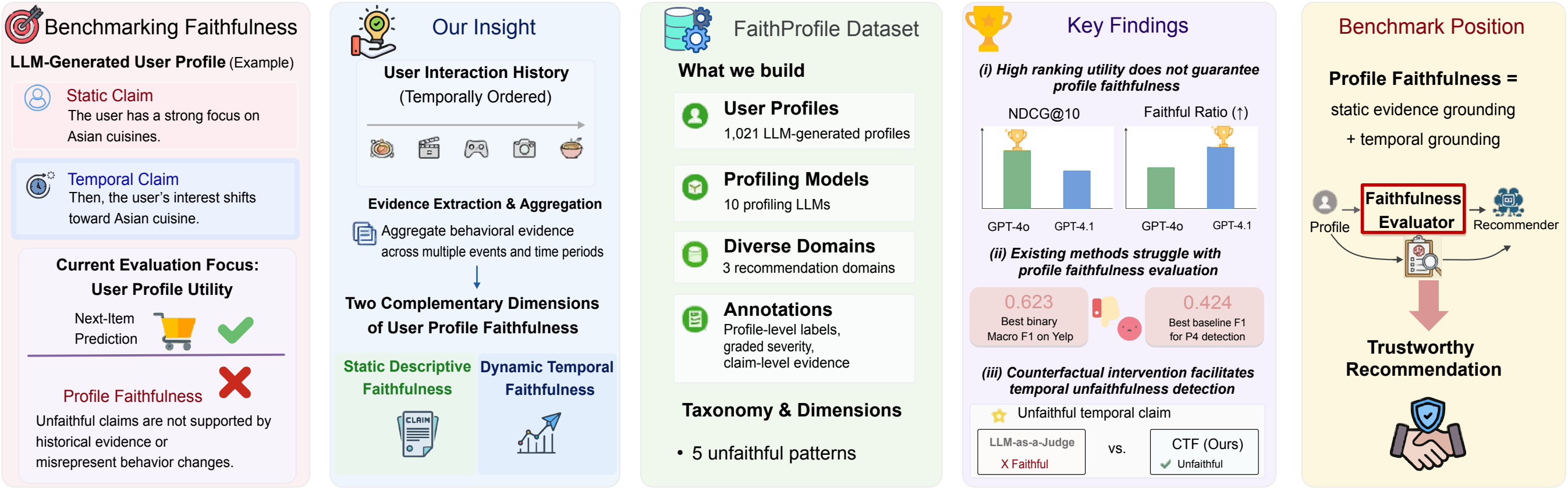}
    \caption{Overview of \textsc{FaithProfile-Bench}. Generated profiles may improve recommendations while misrepresenting source histories, raising trustworthiness concerns~\cite{fan2022comprehensive}. \textsc{FaithProfile-Bench} evaluates profile-level and pattern-level faithfulness.}
    \label{fig:teaser}
\end{figure*}

\section{Introduction}

Recent advances in large language models (LLMs) have enabled a new paradigm of LLM-based recommender systems, in which natural-language (NL) user profiles are increasingly used to transform fragmented behavioral records into interpretable descriptions of users' interests.
As LLM-based recommenders often struggle with long and noisy interaction histories~\cite{wang2025lettingo}, NL profiles provide a compact representation of user histories for downstream recommenders~\cite{ramos2024transparent,zhang2026proex,zhou2024language,fan2022comprehensive}.
The growing reliance on NL profiles in recommendation raises an important question of how to evaluate their quality.

Existing studies primarily assess NL user profiles in terms of
their \textit{recommendation utility}: a profile is considered effective if it improves ranking performance. However, this utility-oriented view focuses on next-item ranking performance rather than whether profile claims are supported by users' observed histories. A profile can improve ranking accuracy even when individual claims lack support in the user's interaction history. For example, the generated profile in Table~\ref{tab:pattern-taxonomy} describes a user as ``likely to be male,'' although the observed interactions provide no evidence for this inference. Such unsupported claims may misrepresent users when profiles are presented as explanations or persist across recommendation sessions when recommender agents retain them as long-term memory~\cite{chen2026intentlens,chen2026rectoolbench}.
These concerns motivate the evaluation of \emph{user profile faithfulness}, which measures the extent to which claims in a generated profile are supported by the user's observed interaction history.

Evaluating user profile faithfulness differs from assessing faithfulness in conventional text summarization in both the structure of evidence and the types of errors that arise. As illustrated in Figure~\ref{fig:teaser}, the evidence supporting a profile claim may span multiple heterogeneous interactions recorded at different points in time.
Verifying a description of a user's interests requires examining the relevant interactions, whereas verifying a change in those interests further requires comparing behavioral evidence across time periods.
Accordingly, we distinguish two complementary dimensions of profile faithfulness: \textbf{static descriptive faithfulness}, which concerns whether claims about user attributes and behaviors are supported by observed interactions, and \textbf{dynamic temporal faithfulness}, which concerns whether claims about behavior transitions accurately reflect when and how user behavior changes.
However, existing evaluation resources largely overlook these dimensions and lack the fine-grained annotations needed to diagnose why a profile is unfaithful.

To mitigate this benchmark gap, we introduce \textbf{FaithProfile-Bench}, the first benchmark for directly evaluating the faithfulness of NL user profiles. FaithProfile-Bench contains 1,021 profiles generated by 10 LLMs across three public recommendation datasets. Each profile is accompanied by claim-level evidence annotations, binary and graded profile-level faithfulness labels, and a five-category taxonomy of unfaithful patterns spanning static errors and temporal distortions. By explicitly separating static descriptive faithfulness from dynamic temporal faithfulness, the benchmark supports fine-grained evaluation and diagnosis beyond aggregate downstream utility.
Using annotated profiles, we examine the relationship between utility and faithfulness. Across the evaluated profiling models, the association is weak and inconsistent across datasets, providing no reliable evidence that ranking utility reflects whether profile claims are grounded in user history.
We then benchmark representative faithfulness evaluators and find that they transfer poorly to user profiling, particularly for temporal unfaithfulness. 
To alleviate this, we introduce \textbf{Counterfactual Temporal Faithfulness (CTF)}, a novel diagnostic evaluator.
CTF perturbs the interaction order while preserving content, creating a controlled counterfactual that isolates the temporal structure.
It compares profiles generated from the original and perturbed histories to check whether dynamic claims are grounded in the corresponding histories and change consistently with the temporal intervention.

Overall, this work extends profile-quality evaluation beyond downstream utility by considering \textit{faithfulness to the source history} as a complementary dimension.
\textsc{FaithProfile-Bench} enables the direct assessment of NL profile faithfulness through expert annotations, a fine-grained taxonomy, and evaluation protocols.
Our main contributions are as follows:
\begin{itemize}
    \item \textbf{The first benchmark for evaluating user-profile faithfulness.}
We present the first study of whether natural-language user profiles are grounded in users' observed interaction histories, establishing profile faithfulness as a distinct evaluation problem beyond downstream recommendation utility. We built \textbf{FaithProfile-Bench}, an evidence-grounded benchmark with expert annotations, claim-level evidence, profile-level labels, and a five-category taxonomy of static and temporal unfaithfulness.

\item \textbf{Benchmark findings.}
We show that downstream ranking utility is a weak and inconsistent proxy for profile faithfulness across datasets and analysis levels, indicating that ranking performance alone cannot certify whether profile claims are grounded in user history. We further find that representative faithfulness evaluators transfer poorly to this setting, especially for temporal unfaithfulness.

\item \textbf{A temporal diagnostic evaluator.}
We introduce \textbf{Counterfactual Temporal Faithfulness (CTF)}, which perturbs interaction order while preserving interaction content to assess whether temporal claims remain grounded and respond consistently to the intervention. Empirical results show that CTF more effectively identifies temporal unfaithfulness than existing baselines. 

\end{itemize}

\begin{table*}[tp]
\centering
\small
\setlength{\tabcolsep}{4pt}
\renewcommand{\arraystretch}{1.12}
\caption{The FaithProfile taxonomy (P1--P5) with representative examples.
Patterns co-occur within a profile. Bold text highlights the unfaithful parts of the profile, and evidence is abbreviated for readability.}
\label{tab:pattern-taxonomy}
\begin{tabular}{
@{}p{0.05\textwidth}
  p{0.15\textwidth}
  p{0.3\textwidth}
  p{0.43\textwidth}@{}
}
\toprule
\textbf{ID} & \textbf{Pattern} & \textbf{Definition} &
\textbf{Example and relevant evidence} \\
\midrule

\multicolumn{4}{@{}l}{
\color{blue!50!white}
\textit{\textbf{Static descriptive faithfulness }: user behavioral descriptions that can be assessed without considering interaction order.}
}\\

P1 &
Unsupported Content Hallucination &
Content, preferences, item attributes, or user behaviors that are unsupported by or
inconsistent with the interaction history. &
A user profile lists hotels in \textbf{Paris, Tokyo, and Singapore}
among the user's reviewed destinations. The history contains no reviews for
these locations. \\

P2 &
Behavioral Overgeneralization &
Generalizes from sparse, isolated, or mixed evidence to a broad or dominant
characterization. &
A generated profile claims that the user
\textbf{pivots almost exclusively to East/Southeast Asia} after one poor stay. The original history still
contains frequent stays outside this region. \\

P3 &
Unsupported Attribution &
Attributes demographic, personal, or identity-related characteristics without
sufficient behavioral evidence. &
A generated profile
concludes that the user is \textbf{likely to be male}. The original user review behavior alone
does not support this demographic inference. \\

\midrule
\multicolumn{4}{@{}l}{
\color{cyan!50}
\textit{\textbf{Dynamic temporal faithfulness}: profile claims that involve event chronology
or behavioral changes over time.}
}\\

P4 &
Temporal Event Distortion &
Misrepresents the order, timing, or relative recency of observed interactions
or events. &
A profile states that the traveller \textbf{began in Brisbane}. Indeed, Brisbane interactions are interleaved with visits
to Asian and European locations rather than occurring at the beginning. \\

P5 &
Unsupported Temporal Evolution &
Describes a behavioral transition, trend, or direction of change that is not supported by the interaction sequence. &
A profile says that the user's dining
\textbf{shifted entirely to Philadelphia}. Indeed, the user has consistently rated South Jersey locations highly throughout history. \\

\bottomrule
\end{tabular}
\end{table*}

\section{User Profile Faithfulness: Task Formulation and Unfaithfulness Taxonomy}
\label{sec:preliminary}

Natural language (NL) user profiles summarize observed user behavior in free text~\cite{radlinski2022natural}. In LLM-based sequential recommendation, they provide compact and interpretable representations of long interaction histories~\cite{wang2025lettingo}. Given a temporally ordered interaction history $\mathbf{H}_u$, a profiling LLM $f_{\mathrm{LLM}}$ generates a profile
\begin{equation}
    \mathbf{P}_u = f_{\mathrm{LLM}}(\mathbf{H}_u).
\end{equation}
Although useful for downstream recommendation, $\mathbf{P}_u$ may contain unsupported descriptions, overgeneralized preferences, or distorted temporal narratives. We evaluate whether these profile claims are grounded in the observable evidence in $\mathbf{H}_u$. This objective differs from recovering latent user preferences, for which recommendation logs generally provide no ground truth.

\subsection{Task Formulation}
We formulate user profile faithfulness evaluation as a hierarchical classification over an interaction history--profile pair. The evaluator jointly predicts profile-level unfaithfulness and the fine-grained patterns responsible for that decision.
Formally, given $\mathbf{H}_u$ and $\mathbf{P}_u$, an evaluator $f_{\mathrm{eval}}$ produces
\begin{equation}
    f_{\mathrm{eval}}(\mathbf{H}_u,\mathbf{P}_u)
    = (y_u,\mathbf{z}_u)
    \in \{0,1\}\times\{0,1\}^{K}.
\end{equation}
Here, $y_u=1$ denotes an unfaithful profile, whereas $y_u=0$ denotes a faithful profile. The vector $\mathbf{z}_u$ is a multi-label indicator over $K$ unfaithfulness patterns, with $z_{u,k}=1$ when pattern $k$ occurs. Multiple patterns may co-occur within one profile. In this work, $K=5$ and the two prediction levels satisfy $y_u=\max_{1\leq k\leq K}z_{u,k}$. Thus, a profile is faithful if and only if none of the five patterns is present.

\subsection{Unfaithfulness Taxonomy}
\label{sec:pattern}

We define unfaithfulness at the claim level. Given a generated profile and its observed interaction history $\mathbf{H}_u$, a profile claim is unfaithful if it conflicts with the history or lacks adequate evidence for the characterization it makes. Each unfaithful claim may receive one or more pattern labels. A profile is labeled unfaithful if it contains at least one claim assigned to any of the five patterns below.

Following prior work on fine-grained faithfulness evaluation~\cite{si2026faithlens,maynez2020faithfulness}, we distinguish two complementary sources of error in user profiles. Static descriptive unfaithfulness concerns whether a profile accurately characterizes the user's observed behavior and attributes. Dynamic temporal unfaithfulness concerns whether it preserves the ordering and evolution of that behavior over time. Accordingly, our taxonomy comprises three static patterns (P1--P3) and two temporal patterns (P4--P5).

\noindent\textit{I. Static Descriptive Unfaithfulness.}
These patterns capture errors in behavioral or attribute descriptions that do not depend on the order of interactions.

\begin{itemize}
    \item \noindent\textbf{(P1) Unsupported Content Hallucination} introduces or asserts items, categories, attributes, behaviors, or preferences that are unsupported by, or contradicted by, $\mathbf{H}_u$.
  
    \item \noindent\textbf{(P2) Behavioral Overgeneralization} turns sparse, isolated, or mixed evidence into a broad or dominant characterization of the user. Unlike P1, P2 has some evidential basis, but overstates its scope, frequency, or strength.
   
    \item \noindent\textbf{(P3) Unsupported Attribution} infers demographic, personal, or identity-related attributes that cannot be justified from the observed behavioral evidence.
\end{itemize}

\noindent\textit{II. Dynamic Temporal Unfaithfulness.}
These patterns capture errors that arise when a profile misrepresents chronological evidence or draws unsupported conclusions about behavioral change.

\begin{itemize}
    \item \noindent\textbf{(P4) Temporal Event Distortion} misstates the order, timing, or relative recency of observed interactions or events.

    \item \noindent\textbf{(P5) Unsupported Temporal Evolution} asserts a behavioral transition, trend, or change direction that is not supported by the sequential evidence in $\mathbf{H}_u$. Whereas P4 concerns the chronology of individual events, P5 concerns an unsupported account of how user behavior changes over time.
\end{itemize}

We use the taxonomy throughout this work. Table~\ref{tab:pattern-taxonomy} provides a compact reference for the five patterns and their definitions.

\section{\textsc{FaithProfile} Dataset Construction}
Based on the predefined patterns in Section~\ref{sec:preliminary}, we construct an expert-annotated dataset to systematically identify unfaithful profiles across different recommendation domains, providing ground-truth labels to facilitate standardized faithfulness evaluation. The annotation process of our \textsc{FaithProfile} dataset is shown in Figure~\ref{fig:process}.

\subsection{Dataset Curation}

\noindent\textbf{NL User Profile Generation.}
We use three review-rich sequential recommendation datasets: TripAdvisor, Yelp 2019, and Amazon Movies\&TV. Each dataset contains user--item interactions with item metadata, ratings, and review text. Following~\cite{wang2025lettingo}, we preprocess the data and retain users with at least 70 historical interactions, enabling long-context profile generation and temporal faithfulness analysis. 
NL user profiles are generated using ten profiling LLMs:  \texttt{GPT-4o}, \texttt{GPT-4.1}, \texttt{Qwen3-8B}, \texttt{Gemma3-27B-Instruct}, \texttt{Kimi-K2-Instruct-0905},  
\texttt{Mistral-7B-Instruct-v0.3}, \texttt{HY-\allowbreak 3-\allowbreak Preview},
\texttt{Claude-Sonnet-4.5}, \texttt{DeepSeek-V4-Flash}, and \texttt{Gemini-\allowbreak 3-\allowbreak Flash}. Data statistics and prompt details are reported in Appendix~\ref{app:nl-profile-generation}.

\begin{figure}[t]
    \centering
    \includegraphics[width=0.98\linewidth]{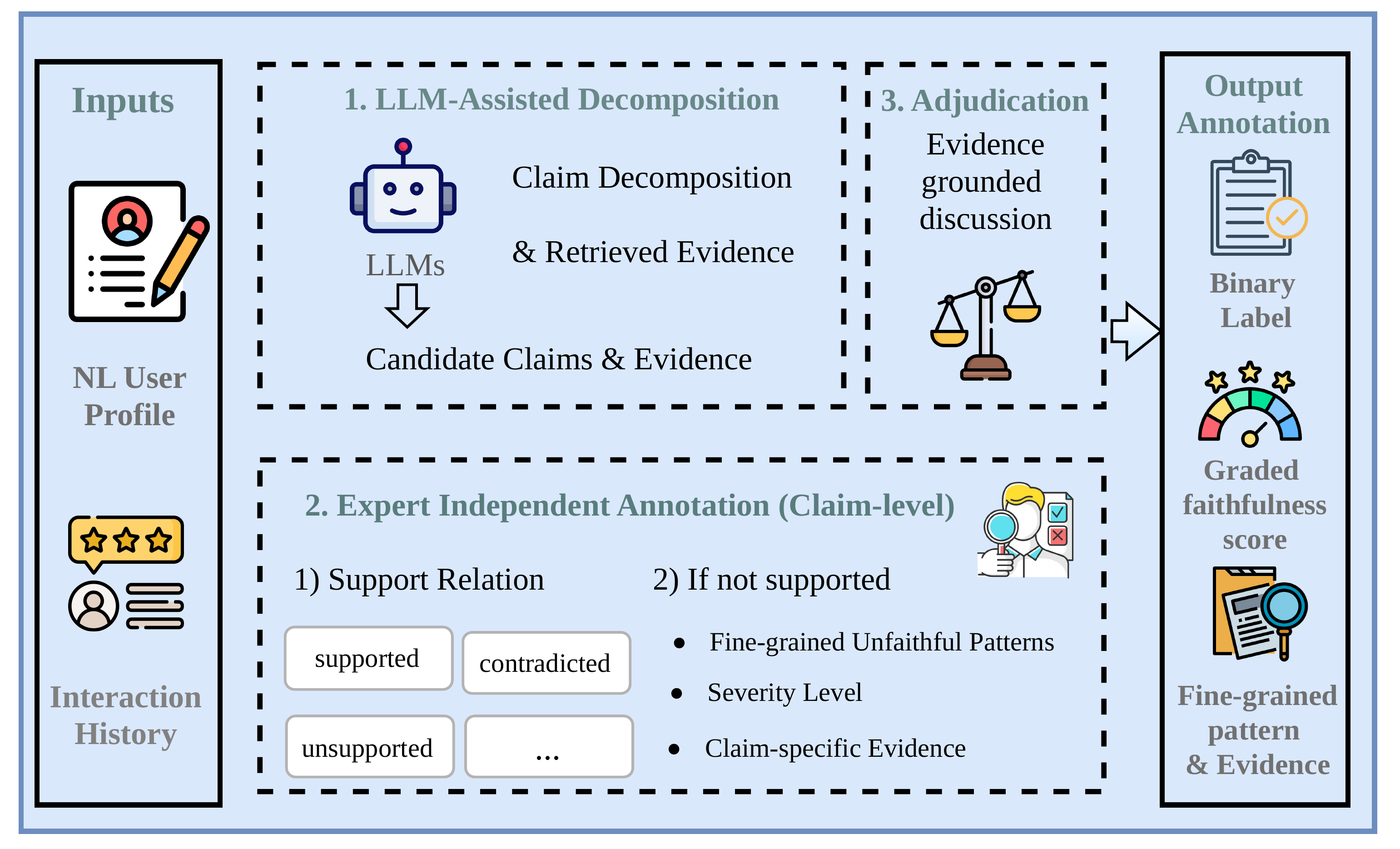}
    \caption{Overview of the data annotation process for building the \textsc{FAITHPROFILE} dataset.}
    \label{fig:process}
\end{figure}

\noindent\textbf{Annotation Protocol.}
We adopt a claim-level human-in-the-loop protocol, as illustrated in Figure~\ref{fig:process}. \textbf{First}, two LLMs (\texttt{GPT-5.4} and \texttt{GLM-5.1}) assist by decomposing each profile into atomic checkable claims and retrieving candidate evidence from the corresponding interaction history. These LLM outputs are used only as annotation aids. 
\textbf{Second}, human experts independently verify each claim against the raw interaction history, assign a support relation, and map non-supported claims to one or more of the five unfaithfulness patterns, since a profile may naturally exhibit multiple types of unfaithfulness.
Each unfaithful claim is further assigned a severity level from 1 to 3, stored as auxiliary metadata.
\textbf{Third}, disagreements are resolved through evidence‑grounded adjudication by human annotators; ambiguous cases with insufficient evidence are discarded. Details about adjudication and profile-level labeling are provided in Appendix~\ref{sec:ann_details}.

\noindent\textbf{Profile-Level Aggregation.}
Profile-level labels are derived from verified claim-level annotations. A profile is labeled faithful only if all checkable claims are supported by the interaction history; otherwise, it is labeled unfaithful and assigned the corresponding pattern labels. To avoid treating all unfaithful profiles as equally severe, we additionally compute a graded faithfulness score based on claim-level severity and categorize profiles into four levels: \texttt{fully\_faithful}, \texttt{mostly\_faithful}, \texttt{partially\_faithful}, and \texttt{largely\_unfaithful}. 

\begin{figure}[t]
    \centering
    \includegraphics[width=\linewidth]{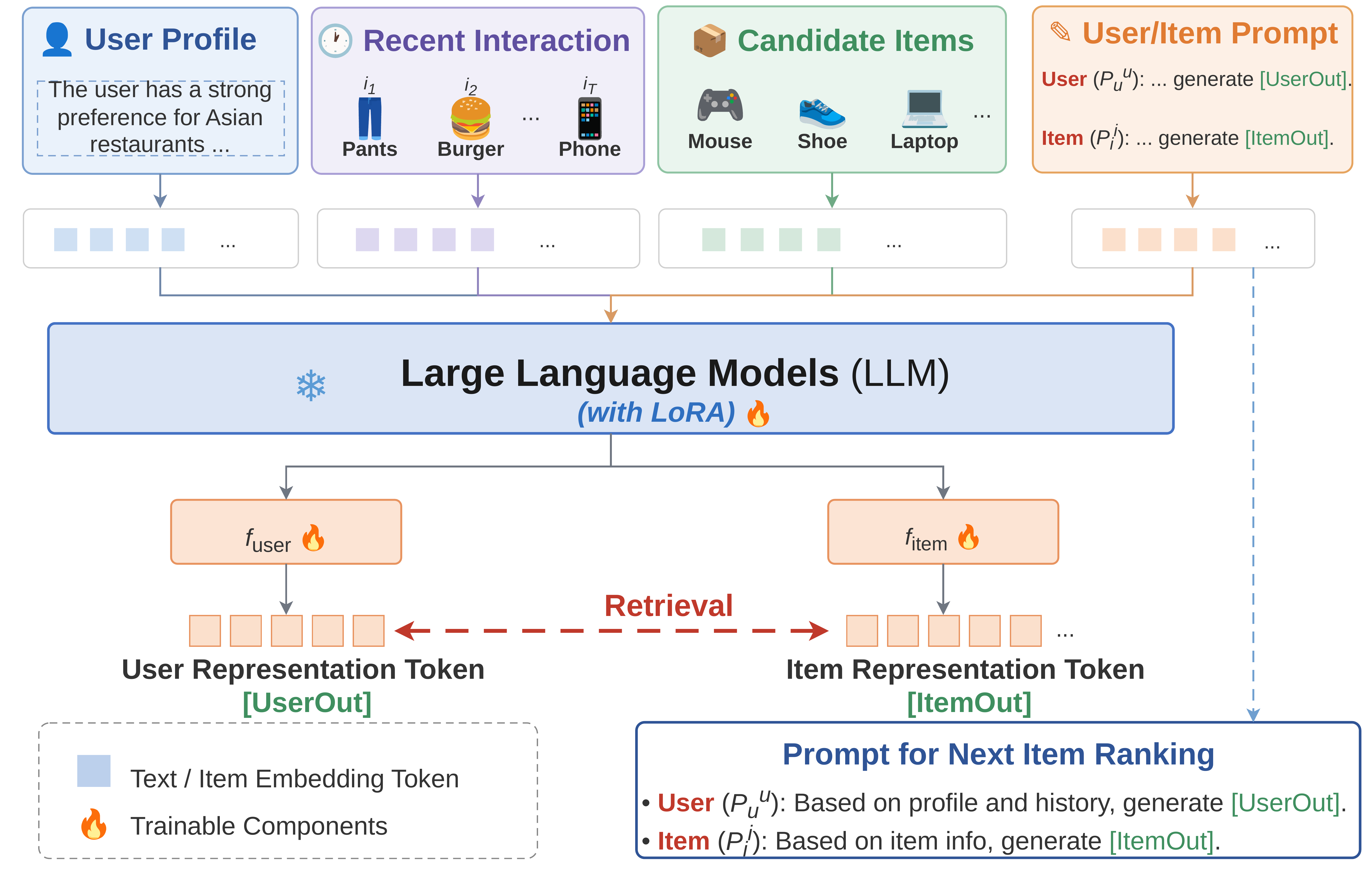}
    \caption{Overview of the NL user profile-based recommender system architecture.}
    \label{fig:recsys}
\end{figure}

\noindent\textbf{Data Statistics.}
The \textsc{FaithProfile} dataset contains 1021 profiles after adjudication. Each instance includes a profile-level label, five pattern labels, claim-level evidence, and severity annotations. We report the graded faithfulness distribution and pattern distribution across datasets and profiling models in Figure~\ref{fig:data1}. We also provide detailed data composition and examples for each unfaithful pattern in Appendix~\ref{sec:ann_details}.

\begin{figure*}[t]
    \centering
    \includegraphics[width=0.99\linewidth]{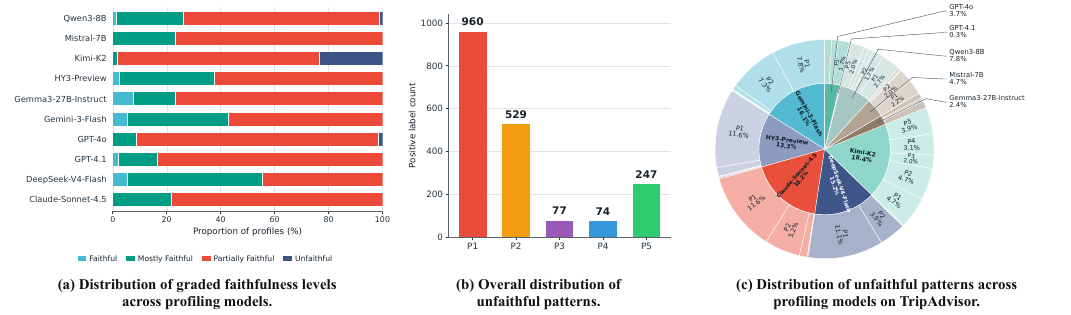}
    \caption{Data statistics of our constructed \textsc{FaithProfile} dataset.}
    \label{fig:data1}
\end{figure*}

\subsection{User Profile Utility Evaluation}
\label{sec:profile-utility}

We use next-item ranking to assess the utility of an NL profile for downstream recommendation. Following~\cite{wang2025lettingo}, we chronologically split each user's interaction sequence into an earlier history and a recent history. The earlier history is summarized into a free-form NL profile describing the user's general preferences and their temporal changes, while the recent history is retained as short-term behavioral context.

\noindent\textbf{Evaluation Setting.}
We evaluate all generated profiles using the same LLM-based sequential recommender, LLM-SRec~\cite{kim2025lost}, instantiated with pretrained \texttt{Llama-3.2-3B-Instruct}, as illustrated in Figure~\ref{fig:recsys}. At inference time, the recommender jointly encodes the NL profile and the textualized recent interactions into a user representation. It separately encodes each candidate item's information into an item representation and ranks candidates by their similarity to the user representation. \textsc{FaithProfile} is a held-out evaluation resource and is not used to train or fine-tune the downstream recommender. We keep the recommender and evaluation protocol fixed across profiling LLMs so that performance differences reflect the utility of their generated profiles.

\noindent\textbf{Evaluation Metrics.}
We report NDCG@10 and Recall@10, and compare each profile-based result with the same recommender trained without an NL profile under matched training settings. Appendix~\ref{sec:profile_rec} details the recommender inputs, scoring function, and training objective.

\begin{table*}[t]
\centering
\caption{Next-item ranking performance with profiles generated by different LLMs. LLM-SRec uses the same recommender without an NL profile. The best result in each column is shown in bold.}
\begin{tabular}{lcccccccc}
\toprule
 \multirow{2}{*}{Name} & \multirow{2}{*}{\shortstack{User\\ Profiling}} &
\multicolumn{2}{c}{Amazon Movies\&TV} &
\multicolumn{2}{c}{Yelp} &
\multicolumn{2}{c}{TripAdvisor} \\
\cmidrule(lr){3-4} \cmidrule(lr){5-6} \cmidrule(lr){7-8}
& & NDCG@10 & Recall@10 & NDCG@10 & Recall@10 & NDCG@10 & Recall@10 \\
\midrule
LLM-SRec & \textcolor{red}{\ding{55}} & 0.2634 & 0.4500 & 0.1137 & 0.2256 & 0.1115 & 0.2145\\
\midrule
GPT-4o & \textcolor{green}{\checkmark} & 0.3155 & 0.5325 & 0.1081 & 0.2153 & 0.1618 & 0.3123\\
GPT-4.1 & \textcolor{green}{\checkmark} & 0.3428 & 0.5385 & 0.0996 & 0.2034 & 0.1322 & 0.2618\\
Mistral-7B & \textcolor{green}{\checkmark} & 0.3060 & 0.5273 & 0.0941 & 0.1887 & 0.1276 & 0.2492\\
Qwen3-8B-thinking & \textcolor{green}{\checkmark} & 0.2907 & 0.5161 & 0.0813 & 0.1698 & 0.1127 & 0.2461\\
Gemma3-27B-instruct & \textcolor{green}{\checkmark} & 0.3093 & 0.5295 & 0.0988 & 0.1961 & 0.1256 & 0.2461\\
Gemini-3-Flash & \textcolor{green}{\checkmark} & 0.3176 & 0.5287 & 0.1043 & 0.2091 & 0.1437 & 0.2823\\
HY-3-Preview & \textcolor{green}{\checkmark} & 0.2978 & 0.5183 & 0.0897 & 0.1816 & 0.1189 & 0.2373\\
DeepSeek-V4-Flash & \textcolor{green}{\checkmark} & 0.3308 & 0.5341 & 0.1098 & 0.2187 & 0.1506 & 0.2934\\
Claude-Sonnet-4.5 & \textcolor{green}{\checkmark} & 0.3374 & 0.5362 & 0.1147 & 0.2276 & 0.1568 & 0.3031\\
Kimi-k2-instruct-0905 & \textcolor{green}{\checkmark} & \textbf{0.3455} & \textbf{0.5402} & \textbf{0.1265} & \textbf{0.2486} & \textbf{0.1833} & \textbf{0.3312} \\
\rowcolor{blue!15} $\uparrow$ over LLM-SRec & - & 31.17\% & 20.04\% & 11.26\% & 10.20\% & 64.39\% & 54.41\% \\
\bottomrule
\end{tabular}

\label{tab:llm_results_main}
\end{table*}

\subsection{Empirical Observations}

We analyze the annotated \textsc{FaithProfile} dataset along three dimensions: the relationship between profile utility and faithfulness, variation across profiling
LLMs, and the distribution of unfaithfulness patterns.

\noindent\textbf{\underline{Observation \textcircled{1}:}}
\textbf{Ranking utility does not certify profile faithfulness.}
Table~\ref{tab:llm_results_main} shows that natural-language profiles can improve next-item ranking compared to the no-profile condition. However, ranking performance does not verify whether profile claims are supported by the interaction history. For example, on \texttt{TripAdvisor}, \texttt{GPT-4o} achieves higher NDCG@10 and Recall@10 than
\texttt{GPT-4.1}, although a larger portion of its profiles is annotated as unfaithful.

This pattern is consistent with the model-level analysis in Table~\ref{tab:utility_faithfulness}. Across the ten profiling models on each dataset, the association between NDCG@10 and mean graded faithfulness is weak and inconsistent, ranging from positive on \texttt{TripAdvisor} ($\rho=0.152$) to negative on \texttt{Yelp2019} ($\rho=-0.273$). Neither association is statistically significant, and both bootstrap confidence intervals include zero. The pooled within-dataset standardized association is also close to zero, indicating that NDCG@10 is not a reliable proxy for profile faithfulness.
Direct faithfulness evaluation is therefore still necessary.

\begin{table}[t]
\centering
\caption{Model-level association between NDCG@10 and mean graded faithfulness. Amazon Movies\&TV is excluded due to limited data samples. Entries report Spearman's $\rho$, permutation $p$ values, and 95\% bootstrap CIs.}
\label{tab:utility_faithfulness}
\small
\begin{tabular}{@{}lcccc@{}}
\toprule
Dataset & $n$ & Spearman's $\rho$ & Permutation $p$ &
95\% Bootstrap CI \\
\midrule
TripAdvisor & 10 & $\phantom{-}0.152$ & $0.682$ &
$[-0.617,\ 0.888]$ \\
Yelp2019    & 10 & $-0.273$ & $0.448$ &
$[-0.795,\ 0.716]$ \\
\midrule
Pooled      & 20 & $-0.050$ & $0.880$ &
$[-0.644,\ 0.854]$ \\
\bottomrule
\end{tabular}
\end{table}

\noindent\textbf{\underline{Observation \textcircled{2}:}}
\textbf{Profile faithfulness varies across profiling LLMs.}
Figure~\ref{fig:data1} shows that graded faithfulness varies across profiling models. Some models produce mostly faithful profiles, while others produce profiles that are partially or largely unfaithful. 
The wide distribution of graded faithfulness scores among unfaithful profiles reveals that binary labels alone are insufficient.
% This variation suggests that binary labels cannot distinguish minor unsupported claims from broader distortions of user behavior.

\begin{table*}[t!]
\centering
\caption{Comparison of user-profile unfaithfulness scores produced by different evaluation methods across three recommendation datasets. Scores are based on a binary classification of faithfulness, with the best results highlighted in \textbf{bold}.}
\resizebox{\textwidth}{!}{
\begin{tabular}{lccccccccc}
\toprule
\multirow{2}{*}{\textbf{Method}} 
  & \multicolumn{3}{c|}{\textbf{Amazon Movies\&TV}} 
  & \multicolumn{3}{c|}{\textbf{TripAdvisor}} 
  & \multicolumn{3}{c}{\textbf{Yelp2019}} \\
\cmidrule(lr){2-4}\cmidrule(lr){5-7}\cmidrule(lr){8-10}
  & Bal. Acc. & Macro F1 & Cohen's $\kappa$ 
  & Bal. Acc. & Macro F1 & Cohen's $\kappa$ 
  & Bal. Acc. & Macro F1 & Cohen's $\kappa$ \\
\midrule
\rowcolor{yellow!30}
\multicolumn{10}{c}{\textbf{Profile-level Baselines}} \\
\rowcolor{white}
Random Classifier & 0.516 & 0.393 & 0.007 & 0.473 & 0.349 & -0.004 & 0.552 & 0.348 & 0.010 \\
Rouge~\cite{lin2004rouge} & 0.500 & 0.486 & 0.000 & 0.500 & 0.495 & 0.000 & 0.500 & 0.493 & 0.000 \\
Perplexity~\cite{cui2025stepwise} & 0.471 & 0.471 & -0.058 & 0.498 & 0.494 & -0.008 & 0.494 & 0.490 & -0.017 \\
SummaC-ZS~\cite{laban2022summac} & 0.500 & 0.486 & 0.000 & 0.500 & 0.495 & 0.000 & 0.500 & 0.493 & 0.000 \\
\midrule
\rowcolor{blue!15}
\multicolumn{10}{c}{\textbf{Claim-level Baselines}} \\
\rowcolor{white}
DeBERTa-ANLI~\cite{nie2020adversarial} & 0.535 & 0.200 & 0.009 & 0.608 & 0.273 & 0.013 & 0.588 & 0.181 & 0.011 \\
AlignScore~\cite{zha2023alignscore} & 0.471 & 0.471 & -0.058 & 0.491 & 0.490 & -0.020 & 0.531 & 0.467 & 0.014 \\
MiniCheck~\cite{tang2024minicheck} & 0.513 & 0.461 & 0.009 & 0.409 & 0.336 & -0.014 & 0.539 & 0.444 & 0.014 \\
LLM-as-evaluator~\cite{gu2024survey} & \textbf{0.877} & 0.591 & 0.253 & \textbf{0.841} & 0.596 & 0.218 & 0.791 & 0.511 & 0.116 \\
CoT-Judge~\cite{yu2025improve} & 0.848 & 0.608 & 0.267 & 0.792 & 0.597 & 0.213 & \textbf{0.858} & 0.549 & 0.166 \\
Step-Judge~\cite{wen2025reinforcement} & 0.724 & \textbf{0.688} & \textbf{0.376} & 0.711 & \textbf{0.665} & \textbf{0.331} & 0.780 & \textbf{0.623} & \textbf{0.261} \\
\bottomrule
\end{tabular}
}
\label{tab:benchmark}
\end{table*}

\noindent\textbf{\underline{Observation \textcircled{3}:}}
\textbf{Unsupported content and behavioral overgeneralization are the dominant
 patterns of unfaithfulness.}
Figure~\ref{fig:data1} shows that P1 (Unsupported Content Hallucination) and P2 (Behavioral Overgeneralization) are the most frequent patterns, which means LLM-generated profiles usually introduce content not grounded in the history or generalize from limited and mixed evidence. Temporal unfaithfulness is also frequent: P5 (Unsupported Temporal Evolution) occurs in 247 instances, compared with 74 instances of P4 (Temporal Event Distortion). This suggests that temporal errors more often involve unsupported behavior changes.

\section{\textsc{FaithProfile-Bench}: Benchmarking Existing Faithfulness Evaluators}
\label{sec:bench}
Based on the \textsc{FaithProfile} dataset, we evaluate existing faithfulness methods against expert annotations. The benchmark supports two related prediction tasks. The first is profile-level binary detection, with
ground-truth label $y_u$. A profile is unfaithful if at least one of its checkable claims is assigned any pattern in P1--P5, and faithful otherwise.
The second is fine-grained multi-label detection, which predicts the profile-level pattern vector $\mathbf{z}_u$ over P1--P5.

\subsection{Experiment Setting}

\noindent\textbf{Baselines.}
We group the baselines by scoring granularity.  
\textbf{(i) Profile-level baselines} include a random classifier, ROUGE~\cite{lin2004rouge}, perplexity-based scoring~\cite{cui2025stepwise}, and SummaC-ZS~\cite{laban2022summac}. These methods directly score the complete profile--history pair.
\textbf{(ii) Claim-level baselines} include DeBERTa-ANLI~\cite{nie2020adversarial},
AlignScore~\cite{zha2023alignscore},
MiniCheck~\cite{tang2024minicheck},
LLM-as-evaluator~\cite{gu2024survey}, COT-Judge~\cite{yu2025improve}, and Step-Judge~\cite{wen2025reinforcement}.
We apply each method to atomic profile claims and aggregate its outputs into a profile-level binary prediction.  

Fine-grained P1--P5 detection requires claim-level reasoning over interaction history and cross-claim relations. Support-based baselines, including SummaC-ZS, DeBERTa-ANLI, AlignScore, and MiniCheck, do not natively distinguish P1--P5.
Thus, we adapt only CoT-Judge, Step-Judge, and LLM-as-evaluator to fine-grained detection using the same P1--P5 rubric and structured output schema.

\noindent\textbf{Implementations.}
The evaluated methods score either the complete profile--history pair or individual profile claims. For binary detection, we threshold profile-level scores directly. Score-based methods are calibrated using an auxiliary set with disjoint user histories. For methods that return binary judgments on individual claims, we label a profile as unfaithful if any claim is judged unsupported.  We select the threshold that maximizes Macro F1 on the calibration set and fix it for benchmark evaluation. Implementation details of methods are provided in Appendix~\ref{app:bench-implementation-details}.

\noindent\textbf{Evaluation Metrics.} For binary profile-level detection, we report Cohen's $\kappa$, Balanced Accuracy, and Macro F1 against $y_u$. For multi-label unfaithful pattern detection, we report precision and F1 for each unfaithful pattern P1--P5.

\subsection{Experimental Results}

\begin{figure}[tp]
    \centering
    \includegraphics[width=0.495\linewidth]{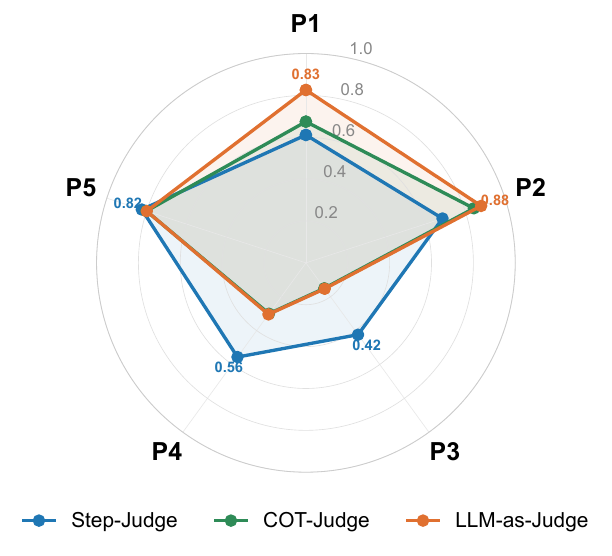}
    \hfill
    \includegraphics[width=0.495\linewidth]{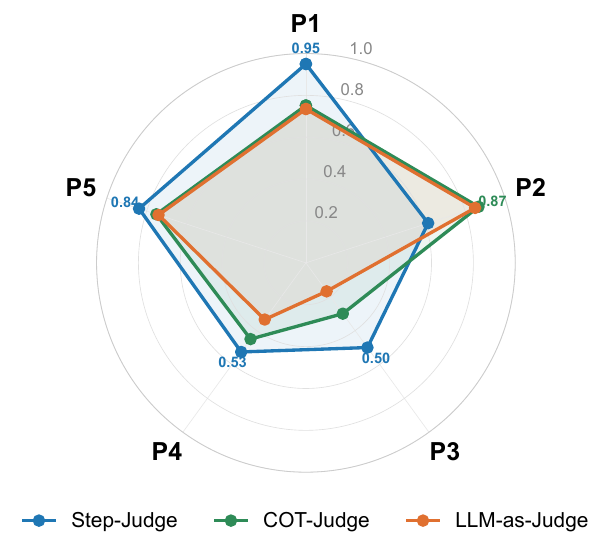}
    \caption{Pattern-level unfaithfulness prediction performance: F1 score by pattern (left) and precision score (right).}
    \label{fig:radar_chart}
\end{figure}

Table~\ref{tab:benchmark} reports binary profile-level detection results, whereas Figure~\ref{fig:radar_chart} reports the corresponding per-pattern results.

% \noindent\textbf{\underline{Observation \textcircled{1}:}} 
% \textbf{Existing generic evaluators struggle to judge profile faithfulness.}
% Among the claim-level baselines, Step-Judge consistently achieves the highest or tied Macro F1 across all three recommendation domains. However, performance remains low across methods: the best Macro F1 is below 0.55, and Cohen's $\kappa$ remains below 0.115. These results indicate that existing evaluators show limited agreement with expert annotations in assessing the binary faithfulness of user profiles.

% \noindent\textbf{\underline{Observation \textcircled{2}:}} 
% \textbf{Local support aggregation fails to capture global profile consistency.}
% Although DeBERTa-ANLI yields the highest balanced accuracy on some splits, it suffers from a steep drop in Macro F1 on Amazon Movies\&TV and Yelp2019. Similarly, domain-agnostic fact-checkers like AlignScore and MiniCheck yield near-zero or negative $\kappa$ on most datasets. These discrepancies indicate that aggregating independent sentence-level support signals is insufficient for user-profile verification. Since unfaithfulness is often distributed or implicit across a long user timeline, local detectors fail to capture the global contextual dependencies inherent in user interaction histories.

\noindent\textbf{\underline{Observation \textcircled{1}:}}
\textbf{Existing generic evaluators struggle to judge profile faithfulness.}
Step-Judge achieves the highest Macro F1 on all three datasets.
It also achieves the highest Cohen's $\kappa$ on each dataset. The ranking differs for balanced
accuracy: LLM-as-evaluator leads on Amazon Movies\&TV and TripAdvisor,
whereas CoT-Judge leads on Yelp2019. These results indicate that existing evaluators show limited agreement with expert annotations in assessing the binary faithfulness of user profiles.

\noindent\textbf{\underline{Observation \textcircled{2}:}}
\textbf{Local support scores show limited agreement with profile-level labels.}
Although DeBERTa-ANLI achieves balanced accuracy above 0.50 on all three
datasets, it has the lowest Macro F1 on each (0.181--0.273).
AlignScore and MiniCheck likewise show little agreement with expert labels,
with Cohen's $\kappa$ ranging from $-0.058$ to $0.014$.
These results suggest that local support scores alone are insufficient
for profile-level verification on this benchmark.

\noindent\textbf{\underline{Observation \textcircled{3}:}} 
\textbf{Detection difficulty is highly pattern-specific, bottlenecked by temporal ordering.}
Evaluating fine-grained unfaithfulness pattern detection reveals that the adapted judges detect static preference distortions (P1) and coarse temporal trends (P5) with moderate success. However, the judges generally achieve lower F1 on event-order errors (P4) than on unsupported temporal trends (P5), suggesting that errors in chronology are harder for them to detect. This gap motivates the temporal diagnostic in the next section.

\section{CTF: A Counterfactual Diagnostic for Temporal Faithfulness}
\label{sec:ctf-diagnostic}

Existing evaluators measure faithfulness from individual history--profile pairs. This setting can identify errors within a given pair, but does not test how a profiling model responds to a controlled change in temporal structure. Thus, we introduce \textbf{Counterfactual Temporal Faithfulness (CTF)}, a new diagnostic evaluator for temporal faithfulness. CTF compares profiles generated from an original user history and its temporally reversed counterpart. It examines whether temporal claims are supported by their respective histories and whether order-dependent claims change consistently under reversal. CTF focuses on P4 (\textit{Temporal Event Distortion}) and P5 (\textit{Unsupported Temporal Evolution}), complementing general profile-level evaluation with a targeted temporal diagnostic.

\subsection{Controlled Temporal Intervention}

Let $\mathbf{H}_u^{\mathrm{ori}}$ denote the original user history. CTF constructs a counterfactual history
$\mathbf{H}_u^{\mathrm{cf}}
    =
    \mathrm{Rev}\bigl(\mathbf{H}_u^{\mathrm{ori}}\bigr)$
by reversing the interaction order while preserving the content of each interaction (i.e., item, rating, and review). Using the same profiling model and generation settings, we obtain
\begin{equation}
    \mathbf{P}_u^{c}
    =
    f_{\mathrm{LLM}}\bigl(\mathbf{H}_u^{c}\bigr),
    \qquad
    c\in\{\mathrm{ori},\mathrm{cf}\}.
\end{equation}
Inspired by causal invariance~\cite{peters2016causal}, CTF treats temporal reversal as a controlled intervention~\cite{han2026rfeval}. Temporally invariant descriptions should remain stable, whereas claims about interaction order or behavioral evolution should change in accordance with the intervention.

\begin{figure}[t]
    \centering
    \includegraphics[width=0.9\linewidth]{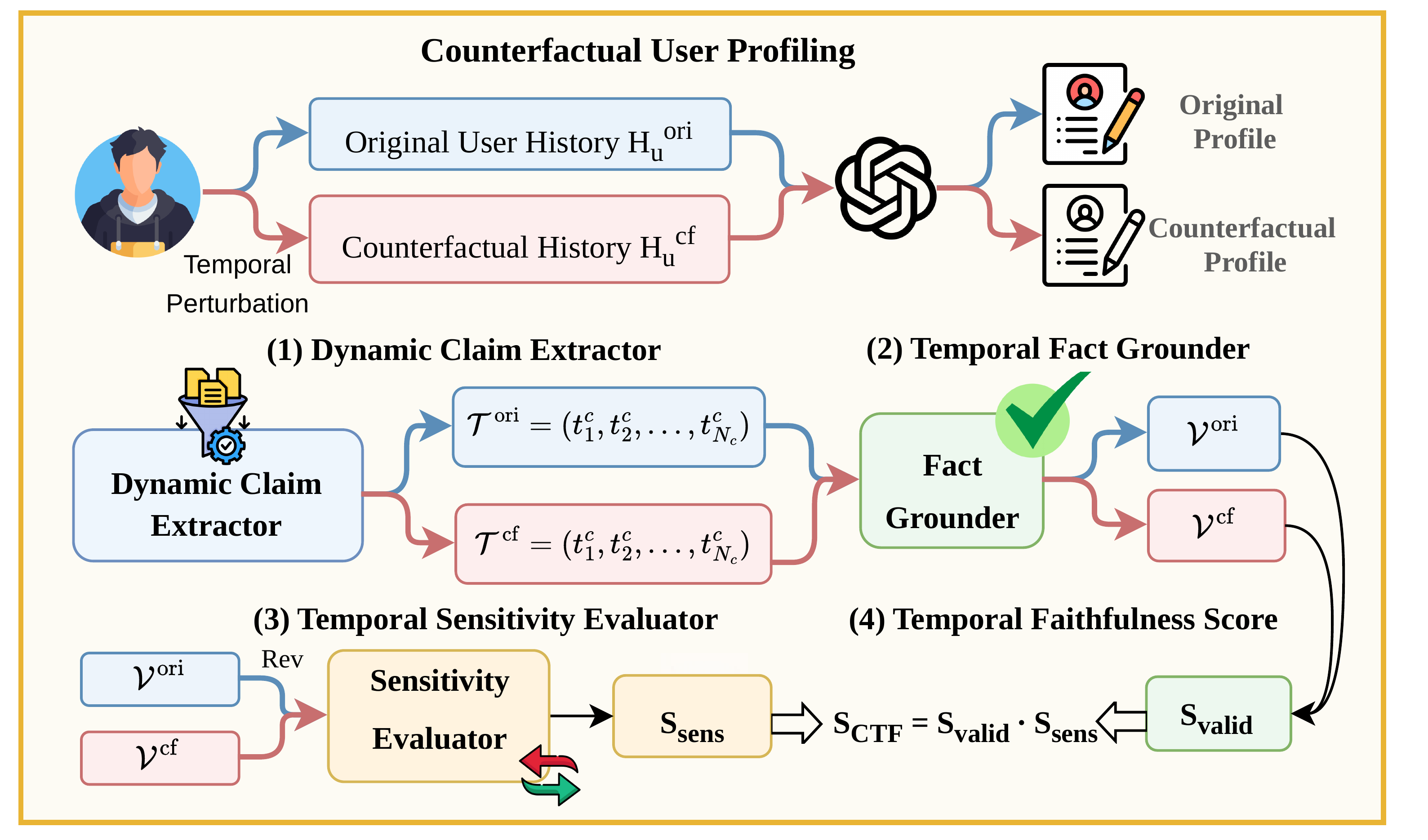}
    \caption{Illustration of the proposed CTF framework.}
    \label{fig:ctf-diagnostic}
\end{figure}

\subsection{Diagnostic Procedure}

For each user, CTF evaluates the original and counterfactual conditions,
$c\in\{\mathrm{ori},\mathrm{cf}\}$, through three consecutive stages. 

\noindent\textbf{Dynamic claim extraction.}
Given a profile $\mathbf{P}_u^c$, the extractor identifies temporal claims whose validity depends on interaction order or behavioral progression, while filtering out static descriptions. 
The retained claims are kept in their order of appearance in the profile, forming $\mathcal{T}^{c}=(t_1^c,\ldots,t_{N_c}^c)$.
If neither condition yields temporal claims, CTF abstains from scoring the instance.

\noindent\textbf{Temporal grounding.}
Given $\mathcal{T}^{c}$ and the corresponding user history $\mathbf{H}_u^{c}$, the grounder verifies each temporal claim against the history. The supported claims retain their temporal order and form
$\mathcal{V}^{c}\subseteq\mathcal{T}^{c}$.
Let $\mathcal{C}^{+}=\{c\in\{\mathrm{ori},\mathrm{cf}\}:|\mathcal{T}^{c}|>0\}$ denote the conditions with non-empty temporal claim sets. We define factual validity as their mean grounding rate:
\begin{equation}
    S_{\mathrm{valid}}
    =
    \frac{1}{|\mathcal{C}^{+}|}
    \sum_{c\in\mathcal{C}^{+}}
    \frac{|\mathcal{V}^{c}|}{|\mathcal{T}^{c}|}.
\end{equation}

\noindent\textbf{Temporal sensitivity.}
Given $\mathcal{V}^{\mathrm{ori}}$ and $\mathcal{V}^{\mathrm{cf}}$, CTF tests whether the grounded temporal content changes consistently under reversal. We use
$\hat{\mathcal{V}}=\mathrm{Rev}(\mathcal{V}^{\mathrm{ori}})$
as the counterfactual target and compute the longest order-preserving behavioral alignment:
\begin{equation}
    m
    =
    \left|
    \mathrm{Align}
    \bigl(\mathcal{V}^{\mathrm{cf}},\hat{\mathcal{V}}\bigr)
    \right|.
\end{equation}
Two claims are behaviorally aligned when they describe the same underlying behavior, while temporal correctness is assessed separately against the corresponding ordered histories. For non-empty validated sequences, we define
\begin{equation}
    A_{\mathrm{cf}}
    =
    \frac{m}{|\mathcal{V}^{\mathrm{cf}}|},
    \qquad
    A_{\mathrm{tar}}
    =
    \frac{m}{|\mathcal{V}^{\mathrm{ori}}|}.
\end{equation}
Here, $A_{\mathrm{cf}}$ penalizes unmatched claims in the counterfactual profile, while $A_{\mathrm{tar}}$ penalizes expected claims that are missing after temporal intervention. The temporal sensitivity score is calculated by their harmonic mean ($S_{\mathrm{sens}}=0$ if either validated sequence is empty):
\begin{equation}
    S_{\mathrm{sens}}
    =
    \frac{2A_{\mathrm{cf}}A_{\mathrm{tar}}}
    {A_{\mathrm{cf}}+A_{\mathrm{tar}}}.
\end{equation}

\noindent\textbf{Temporal faithfulness score.}
Finally, CTF combines factual validity and temporal sensitivity:
\begin{equation}
    S_{\mathrm{CTF}}
    =
    S_{\mathrm{valid}}\cdot S_{\mathrm{sens}}.
\end{equation}
A high $S_{\mathrm{CTF}}$ requires temporal claims to be grounded in their corresponding histories and to respond consistently to temporal reversal.

\begin{figure}[t]
    \centering
\includegraphics[width=0.98\linewidth]{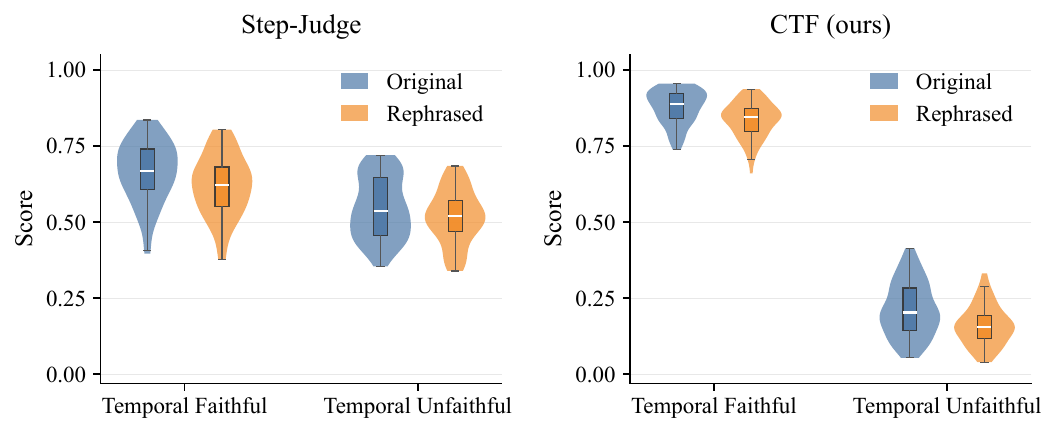}
    \caption{Score distributions under original and temporally perturbed histories. CTF exhibits greater sensitivity to temporal perturbations than Step-Judge.}
    \label{fig:ctf-diagnostic-violin}
\end{figure}

\subsection{Diagnostic Results}

We compare CTF with Direct-Judge, CoT-Judge, and Step-Judge on the same temporal subset. The subset contains 241 profiles with temporal claims and expert P4/P5 annotations. All methods use \texttt{GPT-4o} with temperature 0.

\noindent\textbf{Performance comparison.} As shown in Table~\ref{tab:ctf-diagnostic}, CTF consistently improves F1 score across all temporal unfaithful patterns, suggesting that temporal faithfulness may not be captured by vanilla claim-level verification alone. P4 remains challenging because event-level temporal distortion requires fine-grained order reasoning. These results highlight the challenge of evaluating both claim grounding and consistency with the temporal structure of user history.

\begin{table}[t]
\centering
\caption{P4, P5, and temporal-unfaithful F1 on expert-annotated original profiles.}
\label{tab:ctf-diagnostic}
\setlength{\tabcolsep}{10pt}
\begin{tabular}{@{}lccc@{}}
\toprule
\textbf{Method} & \textbf{P4} & \textbf{P5} & \textbf{Temporal} \\
\midrule
Direct-Judge  & 0.000 & 0.477 & 0.532 \\
CoT-Judge     & 0.358 & 0.548 & 0.564 \\
Step-Judge    & 0.424 & 0.480 & 0.507 \\
CTF (ours)   & \textbf{0.464} & \textbf{0.659} & \textbf{0.705} \\
\bottomrule
\end{tabular}
\end{table}

\noindent\textbf{Ablation results.}
Removing temporal reversal yields the largest F1 drop for event-order errors
(P4), unsupported behavioral changes (P5), and temporal unfaithfulness overall.
Removing grounding also lowers F1 for both error types. By contrast, removing
sensitivity lowers P4 and overall temporal F1.

\begin{table}[t]
\centering
\caption{Ablation results on the temporal diagnostic (F1). CTF combines temporal grounding, reversal, and sensitivity.}
\label{tab:ctf-diagnostic-ablation}
\small
\setlength{\tabcolsep}{6pt}
\begin{tabular}{@{}lccc@{}}
\toprule
\textbf{Variant} & \textbf{P4} & \textbf{P5} & \textbf{Temporal} \\
\midrule
CTF & \textbf{0.464} & \textbf{0.659} & \textbf{0.705} \\
\quad w/o temporal sensitivity & 0.343 & 0.659 & 0.405 \\
\quad w/o temporal grounding   &  0.245 & 0.440 & 0.459 \\
\quad w/o temporal reversal    & 0.111 & 0.125 & 0.141 \\
\bottomrule
\end{tabular}
\end{table}

\noindent\textbf{Sensitivity analysis.}
As a case study, Figure~\ref{fig:ctf-diagnostic-violin} compares our method with a representative baseline model in terms of judge score distributions under the original and perturbed histories.
Step-Judge assigns similar scores to profiles from both conditions, indicating weak sensitivity to temporal order. CTF separates temporally faithful and unfaithful profiles more clearly because its diagnostic explicitly tests the response to reversal.

\noindent\textbf{Costs.} The CTF diagnostic requires four LLM calls per profile, with an average latency of 4.6 seconds. 

\section{Related Work}

\noindent\textbf{Natural-language User Profiles for Recommendation.}
User profiling is a core mechanism for modeling long-term user preferences in recommender systems. Recent work increasingly expresses profiles in natural language, summarizing interaction histories and side information into interpretable context for prompting, representation learning, or ranking~\cite{radlinski2022natural,zhang2024guided,ren2024representation,chen2023fairly, xi2024towards,gao2024end,arustashvili2026scinup}. Profile-centric systems further improve how these summaries are generated and used through transparent profile construction, profile extrapolation, and distribution shaping~\cite{ramos2024transparent,wang2025lettingo,zhang2026proex,zhang2026promax}. In parallel, LLM-based recommenders~\cite{chen2025c2kd} have progressed from language-based recommendation and zero-shot prompting to alignment with collaborative signals~\cite{geng2022recommendation,wang2023generative,kang2023llms,bao2023bi,bao2023tallrec,liao2024llara}. 
Recent work has further studied temporally evolving profiles and continuous profile maintenance~\cite{sabouri2025temporal,wang2026streamprofilebench}, profile steerability~\cite{zhou2026steereval} and agent responses to profile edits in personalization settings~\cite{yang2026apeb}.
However, these studies primarily assess profile quality through downstream utility~\cite{wang2025lettingo,chen2025c2kd}, leaving the faithfulness of profile claims to users’ historical behaviors underexplored. 

\noindent\textbf{Faithfulness Evaluation for Generated Text.}
Faithfulness evaluation examines whether generated content is supported by its source. Early research focused on hallucinations and factual inconsistencies in abstractive summarization~\cite{maynez2020faithfulness}. Representative methods assess faithfulness through entailment, question answering, or source--claim alignment. In particular, AlignScore learns a unified alignment function across verification tasks~\cite{zha2023alignscore}, MiniCheck provides efficient claim-level judgments using compact fact-checking models~\cite{tang2024minicheck}, and recent work supports finer-grained error detection and explanation~\cite{si2026faithlens}. However, these methods mainly assume a single source document~\cite{fostiropoulos2026gistbench,ju2026faithfulness}, whereas user-profile evidence spans long, heterogeneous, and temporally ordered interactions. Our FaithProfile-Bench addresses this gap through claim-level evidence grounding and fine-grained error diagnosis to evaluate both static and dynamic claims within user profiles.

\section{Conclusion}
% We introduce \textsc{FaithProfile-Bench}, the first benchmark for evaluating the faithfulness of NL user profiles in recommendations, comprising 1,060 expert-annotated profiles and a counterfactual diagnostic for temporal faithfulness. Our results show that recommendation utility does not reliably reflect profile faithfulness and that existing evaluators struggle with temporal errors, motivating more trustworthy user profiling for LLM-based recommendation.

We introduce \textsc{FaithProfile-Bench}, the first benchmark for evaluating the faithfulness of natural-language user profiles for recommendation. It comprises 1,021 expert-annotated profiles and supports both binary profile-level and fine-grained pattern-level evaluation. We further develop \textsc{CTF}, a counterfactual diagnostic for temporal faithfulness. Our results show that recommendation utility does not reliably reflect profile faithfulness, and that existing evaluators struggle with temporal errors. We hope these resources provide a foundation for more trustworthy user profiling and profile faithfulness evaluation in LLM-based recommendation.

\section*{LIMITATIONS}
While our study evaluates a diverse set of representative LLMs, it does not cover all emerging proprietary and open-source models due to substantial API costs and the high computational demands of long-context inference over user interaction histories. Consequently, our observations of the trade-off between faithfulness and utility are limited to the selected architectures. Extending the evaluation to a broader range of models remains an important direction for future work.
In addition, our evaluation focuses on recommendation utility and profile faithfulness, but does not consider human-centric factors. We observe that more verbose NL profiles, although often improving ranking performance, may increase cognitive load for end users. Our current framework does not capture usability-related aspects such as readability or user effort. Future work may explore the relationship among utility, faithfulness, and human-friendly profile design.

\section*{Acknowledgments}
The experimental work was partially supported by the Centre for Large AI Models (CLAIM) at The Hong Kong Polytechnic University. This work was also supported by The Hong Kong Polytechnic University Research Centre for Data Science and Artificial Intelligence (Project No. 4-CE42) and the National Natural Science Foundation of China (Grant Nos.~T2541073 and T2541036).

% \newpage
\bibliographystyle{ACM-Reference-Format}
\bibliography{sample-base}

@String{Springer = "Springer-Verlag" }

@inproceedings{bao2023tallrec,
  title={Tallrec: An effective and efficient tuning framework to align large language model with recommendation},
  author={Bao, Keqin and Zhang, Jizhi and Zhang, Yang and Wang, Wenjie and Feng, Fuli and He, Xiangnan},
  booktitle={Proceedings of the 17th ACM Conference on Recommender Systems},
  pages={1007--1014},
  year={2023}
}

@inproceedings{liao2024llara,
  title={Llara: Large language-recommendation assistant},
  author={Liao, Jiayi and Li, Sihang and Yang, Zhengyi and Wu, Jiancan and Yuan, Yancheng and Wang, Xiang and He, Xiangnan},
  booktitle={Proceedings of the 47th International ACM SIGIR Conference on Research and Development in Information Retrieval},
  pages={1785--1795},
  year={2024}
}

@article{bao2023bi,
  title={A bi-step grounding paradigm for large language models in recommendation systems},
  author={Bao, Keqin and Zhang, Jizhi and Wang, Wenjie and Zhang, Yang and Yang, Zhengyi and Luo, Yancheng and Chen, Chong and Feng, Fuli and Tian, Qi},
  journal={arXiv preprint arXiv:2308.08434},
  year={2023}
}

@inproceedings{xi2024towards,
  title={Towards open-world recommendation with knowledge augmentation from large language models},
  author={Xi, Yunjia and Liu, Weiwen and Lin, Jianghao and Cai, Xiaoling and Zhu, Hong and Zhu, Jieming and Chen, Bo and Tang, Ruiming and Zhang, Weinan and Yu, Yong},
  booktitle={Proceedings of the 18th ACM Conference on Recommender Systems},
  pages={12--22},
  year={2024}
}

@inproceedings{kang2018self,
  title={Self-attentive sequential recommendation},
  author={Kang, Wang-Cheng and McAuley, Julian},
  booktitle={2018 IEEE international conference on data mining (ICDM)},
  pages={197--206},
  year={2018},
  organization={IEEE}
}

@article{chen2026intentlens,
  title={IntentLens: Grounding Underspecified Multimodal Queries for Recommendation via Tool-Augmented Reasoning},
  author={Chen, Xiao and Fang, Dong and Li, Haitao and Li, Qing},
  journal={arXiv preprint arXiv:2611.11346},
  year={2026}
}

@inproceedings{chen2026rectoolbench,
  title={Rectoolbench: Benchmarking recommendation-specific tool orchestration under fuzzy user intent},
  author={Chen, Xiao and Zhao, Yicheng and Wu, Yingying and Chu, Zhendong and Ma, Changyi and Wen, Qingsong and Song, Xuan},
  booktitle={Findings of the Association for Computational Linguistics: EMNLP 2026},
  pages={23958--23983},
  year={2026}
}

@inproceedings{geng2022recommendation,
  title={Recommendation as language processing (rlp): A unified pretrain, personalized prompt \& predict paradigm (p5)},
  author={Geng, Shijie and Liu, Shuchang and Fu, Zuohui and Ge, Yingqiang and Zhang, Yongfeng},
  booktitle={Proceedings of the 16th ACM Conference on Recommender Systems},
  pages={299--315},
  year={2022}
}

@article{wang2023generative,
  title={Generative recommendation: Towards next-generation recommender paradigm},
  author={Wang, Wenjie and Lin, Xinyu and Feng, Fuli and He, Xiangnan and Chua, Tat-Seng},
  journal={arXiv preprint arXiv:2304.03516},
  year={2023}
}

@article{pearl2009causal,
  title={Causal inference in statistics: An overview},
  author={Pearl, Judea},
  year={2009}
}

@inproceedings{kim2025lost,
  title={Lost in Sequence: Do Large Language Models Understand Sequential Recommendation?},
  author={Kim, Sein and Kang, Hongseok and Kim, Kibum and Kim, Jiwan and Kim, Donghyun and Yang, Minchul and Oh, Kwangjin and McAuley, Julian and Park, Chanyoung},
  booktitle={Proceedings of the 31st ACM SIGKDD Conference on Knowledge Discovery and Data Mining V. 2},
  pages={1160--1171},
  year={2025}
}

@article{kang2023llms,
  title={Do llms understand user preferences? evaluating llms on user rating prediction},
  author={Kang, Wang-Cheng and Ni, Jianmo and Mehta, Nikhil and Sathiamoorthy, Maheswaran and Hong, Lichan and Chi, Ed and Cheng, Derek Zhiyuan},
  journal={arXiv preprint arXiv:2305.06474},
  year={2023}
}

@inproceedings{ren2024representation,
  title={Representation learning with large language models for recommendation},
  author={Ren, Xubin and Wei, Wei and Xia, Lianghao and Su, Lixin and Cheng, Suqi and Wang, Junfeng and Yin, Dawei and Huang, Chao},
  booktitle={Proceedings of the ACM web conference 2024},
  pages={3464--3475},
  year={2024}
}

@inproceedings{zhang2024guided,
  title={Guided Profile Generation Improves Personalization with LLMs},
  author={Zhang, Jiarui},
  booktitle={Findings of the Association for Computational Linguistics: EMNLP 2024},
  pages={4005--4016},
  year={2024},
  organization={Association for Computational Linguistics}
}

@article{gu2024survey,
  title={A survey on llm-as-a-judge},
  author={Gu, Jiawei and Jiang, Xuhui and Shi, Zhichao and Tan, Hexiang and Zhai, Xuehao and Xu, Chengjin and Li, Wei and Shen, Yinghan and Ma, Shengjie and Liu, Honghao and others},
  journal={The Innovation},
  year={2024},
  publisher={Elsevier}
}

@article{ramos2024transparent,
  title={Transparent and scrutable recommendations using natural language user profiles},
  author={Ramos, Jerome and Rahmani, Hossen A and Wang, Xi and Fu, Xiao and Lipani, Aldo},
  journal={arXiv preprint arXiv:2402.05810},
  year={2024}
}

@inproceedings{radlinski2022natural,
  title={On natural language user profiles for transparent and scrutable recommendation},
  author={Radlinski, Filip and Balog, Krisztian and Diaz, Fernando and Dixon, Lucas and Wedin, Ben},
  booktitle={Proceedings of the 45th international ACM SIGIR conference on research and development in information retrieval},
  pages={2863--2874},
  year={2022}
}

@inproceedings{zhang2026proex,
  title={ProEx: A Unified Framework Leveraging Large Language Model with Profile Extrapolation for Recommendation},
  author={Zhang, Yi and Zhang, Yiwen and Wang, Yu and Chen, Tong and Yin, Hongzhi},
  booktitle={Proceedings of the 32nd ACM SIGKDD Conference on Knowledge Discovery and Data Mining V. 1},
  pages={1940--1951},
  year={2026}
}

@article{zhang2026promax,
  title={ProMax: Exploring the Potential of LLM-derived Profiles with Distribution Shaping for Recommender Systems},
  author={Zhang, Yi and Zhang, Yiwen and Zheng, Kai and Chen, Tong and Yin, Hongzhi},
  journal={arXiv preprint arXiv:2604.26231},
  year={2026}
}

@inproceedings{wang2025lettingo,
  title={Lettingo: Explore user profile generation for recommendation system},
  author={Wang, Lu and Zhang, Di and Yang, Fangkai and Zhao, Pu and Liu, Jianfeng and Zhan, Yuefeng and Sun, Hao and Lin, Qingwei and Deng, Weiwei and Zhang, Dongmei and others},
  booktitle={Proceedings of the 31st ACM SIGKDD Conference on Knowledge Discovery and Data Mining V. 2},
  pages={2985--2995},
  year={2025}
}

@inproceedings{maynez2020faithfulness,
  title={On faithfulness and factuality in abstractive summarization},
  author={Maynez, Joshua and Narayan, Shashi and Bohnet, Bernd and McDonald, Ryan},
  booktitle={Proceedings of the 58th annual meeting of the association for computational linguistics},
  pages={1906--1919},
  year={2020}
}

@inproceedings{si2026faithlens,
  title={Faithlens: Detecting and explaining faithfulness hallucination},
  author={Si, Shuzheng and Wang, Qingyi and Zhao, Haozhe and Bai, Yuzhuo and Chen, Guanqiao and Luo, Kangyang and Chen, Gang and Qi, Fanchao and Zhang, Minjia and Chang, Baobao and others},
  booktitle={Findings of the Association for Computational Linguistics: ACL 2026},
  pages={14068--14099},
  year={2026}
}

@inproceedings{zha2023alignscore,
  title={AlignScore: Evaluating factual consistency with a unified alignment function},
  author={Zha, Yuheng and Yang, Yichi and Li, Ruichen and Hu, Zhiting},
  booktitle={Proceedings of the 61st Annual Meeting of the Association for Computational Linguistics (Volume 1: Long Papers)},
  pages={11328--11348},
  year={2023}
}

@inproceedings{cui2025stepwise,
  title={Stepwise perplexity-guided refinement for efficient chain-of-thought reasoning in large language models},
  author={Cui, Yingqian and He, Pengfei and Zeng, Jingying and Liu, Hui and Tang, Xianfeng and Dai, Zhenwei and Han, Yan and Luo, Chen and Huang, Jing and Li, Zhen and others},
  booktitle={Findings of the Association for Computational Linguistics: ACL 2025},
  pages={18581--18597},
  year={2025}
}

@article{wen2025reinforcement,
  title={Reinforcement learning with verifiable rewards implicitly incentivizes correct reasoning in base llms},
  author={Wen, Xumeng and Liu, Zihan and Zheng, Shun and Ye, Shengyu and Wu, Zhirong and Wang, Yang and Xu, Zhijian and Liang, Xiao and Li, Junjie and Miao, Ziming and others},
  journal={arXiv preprint arXiv:2506.14245},
  year={2025}
}

@inproceedings{lin2004rouge,
  title={Rouge: A package for automatic evaluation of summaries},
  author={Lin, Chin-Yew},
  booktitle={Text summarization branches out},
  pages={74--81},
  year={2004}
}

@inproceedings{nie2020adversarial,
  title={Adversarial NLI: A new benchmark for natural language understanding},
  author={Nie, Yixin and Williams, Adina and Dinan, Emily and Bansal, Mohit and Weston, Jason and Kiela, Douwe},
  booktitle={Proceedings of the 58th annual meeting of the association for computational linguistics},
  pages={4885--4901},
  year={2020}
}

@article{gao2024end,
  title={End-to-end training for recommendation with language-based user profiles},
  author={Gao, Zhaolin and Zhou, Joyce and Dai, Yijia and Joachims, Thorsten},
  journal={arXiv preprint arXiv:2410.18870},
  year={2024}
}

@article{fostiropoulos2026gistbench,
  title={GISTBench: Evaluating LLM User Understanding via Evidence-Based Interest Verification},
  author={Fostiropoulos, Iordanis and Azhar, Muhammad Rafay and Sawwan, Abdalaziz and Fang, Boyu and Liu, Yuchen and Liu, Jiayi and Yu, Hanchao and Guo, Qi and Wang, Jianyu and Liu, Fei and others},
  journal={arXiv preprint arXiv:2603.29112},
  year={2026}
}

@article{laban2022summac,
  title={SummaC: Re-visiting NLI-based models for inconsistency detection in summarization},
  author={Laban, Philippe and Schnabel, Tobias and Bennett, Paul N and Hearst, Marti A},
  journal={Transactions of the Association for Computational Linguistics},
  volume={10},
  pages={163--177},
  year={2022},
  publisher={MIT Press One Rogers Street, Cambridge, MA 02142-1209, USA journals-info~…}
}

@inproceedings{chen2023fairly,
  title={Fairly adaptive negative sampling for recommendations},
  author={Chen, Xiao and Fan, Wenqi and Chen, Jingfan and Liu, Haochen and Liu, Zitao and Zhang, Zhaoxiang and Li, Qing},
  booktitle={Proceedings of the ACM Web Conference 2023},
  pages={3723--3733},
  year={2023}
}

@inproceedings{chen2025c2kd,
  title={C2kd: Cross-layer and cross-head knowledge distillation for small language model-based recommendation},
  author={Chen, Xiao and Ma, Changyi and Fan, Wenqi and Zhang, Zhaoxiang and Qing, Li},
  booktitle={Findings of the Association for Computational Linguistics: ACL 2025},
  pages={17827--17838},
  year={2025}
}

@article{fan2022comprehensive,
  title={A comprehensive survey on trustworthy recommender systems},
  author={Fan, Wenqi and Zhao, Xiangyu and Chen, Xiao and Su, Jingran and Gao, Jingtong and Wang, Lin and Liu, Qidong and Wang, Yiqi and Xu, Han and Chen, Lei and others},
  journal={arXiv preprint arXiv:2209.10117},
  year={2022}
}

@inproceedings{yu2025improve,
  title={Improve llm-as-a-judge ability as a general ability},
  author={Yu, Jiachen and Sun, Shaoning and Hu, Xiaohui and Yan, Jiaxu and Yu, Kaidong and Li, Xuelong},
  booktitle={Proceedings of the 2025 Conference on Empirical Methods in Natural Language Processing},
  pages={14110--14126},
  year={2025}
}

@inproceedings{tang2024minicheck,
  title={Minicheck: Efficient fact-checking of llms on grounding documents},
  author={Tang, Liyan and Laban, Philippe and Durrett, Greg},
  booktitle={Proceedings of the 2024 Conference on Empirical Methods in Natural Language Processing},
  pages={8818--8847},
  year={2024}
}

@article{peters2016causal,
  title={Causal inference by using invariant prediction: identification and confidence intervals},
  author={Peters, Jonas and B{\"u}hlmann, Peter and Meinshausen, Nicolai},
  journal={Journal of the Royal Statistical Society Series B: Statistical Methodology},
  volume={78},
  number={5},
  pages={947--1012},
  year={2016},
  publisher={Oxford University Press}
}

@article{sabouri2025temporal,
  title={Temporal User Profiling with LLMs: Balancing Short-Term and Long-Term Preferences for Recommendations},
  author={Sabouri, Milad and Mansoury, Masoud and Lin, Kun and Mobasher, Bamshad},
  journal={arXiv preprint arXiv:2508.08454},
  year={2025}
}

@article{wang2026streamprofilebench,
  title={StreamProfileBench: A Benchmark for Fine-Grained User Profile Inference in Real-World Streaming Scenarios},
  author={Wang, Sizhe and Duan, Feiyu and Wang, Juelin and Zhang, Liwen and Wei, Zhongyu},
  journal={arXiv preprint arXiv:2605.25758},
  year={2026}
}

@article{ju2026faithfulness,
  title={Faithfulness-QA: A Counterfactual Entity Substitution Dataset for Training Context-Faithful RAG Models},
  author={Ju, Li and Wang, Junzhe and Zhang, Qi},
  journal={arXiv preprint arXiv:2604.25313},
  year={2026}
}

@article{zhou2026steereval,
  title={SteerEval: A Framework for Evaluating Steerability with Natural Language Profiles for Recommendation},
  author={Zhou, Joyce and Zhou, Weijie and Turnbull, Doug and Joachims, Thorsten},
  journal={arXiv preprint arXiv:2601.21105},
  year={2026}
}

@article{yang2026apeb,
  title={APeB: Benchmarking Personalization Ability of Large Language Model Agents},
  author={Yang, Garry and Chen, Zizhe and Chen, Xinru and Chen, Yongqiang and Wang, Jianxiang and Zou, Deyu and Ding, Linyi and Wu, Jialiang and He, Yunzhong and Gong, Yu and others},
  journal={arXiv preprint arXiv:2607.03162},
  year={2026}
}

@article{zhou2024language,
  title={Language-based user profiles for recommendation},
  author={Zhou, Joyce and Dai, Yijia and Joachims, Thorsten},
  journal={arXiv preprint arXiv:2402.15623},
  year={2024}
}

@inproceedings{arustashvili2026scinup,
  title={SciNUP: Natural Language User Interest Profiles for Scientific Literature Recommendation},
  author={Arustashvili, Mariam and Balog, Krisztian},
  booktitle={European Conference on Information Retrieval},
  pages={432--446},
  year={2026},
  organization={Springer}
}

@article{han2026rfeval,
  title={RFEval: Benchmarking reasoning faithfulness under counterfactual reasoning intervention in large reasoning models},
  author={Han, Yunseok and Lee, Yejoon and Do, Jaeyoung},
  journal={arXiv preprint arXiv:2602.17053},
  year={2026}
}

\appendix

\section{NL Profile Generation}
\label{app:nl-profile-generation}

To generate natural language user profiles, we first construct comprehensive source inputs that reflect each user’s original interaction history, including review texts, item attributes, and user-side attributes. Following the approach in~\cite{ramos2024transparent}, we extract key user reviews from the original data. These reviews are then combined with user- and item-side attributes to form a unified representation of the user’s historical interactions ([interaction\_history]), which serves as the source user history. This source history is subsequently integrated with task instructions to form the prompt for the profiling LLM, as shown in Figure~\ref{tab:prompt1}.

The generation parameters are set as follows: a maximum token length of 400, a temperature of 0.5, and a fixed random seed of 0. We maintain a consistent prompt format across different profiling LLMs to ensure a fair comparison of their user profiling utility and faithfulness. For each recommendation dataset, we uniformly sample a fixed number of eligible users without replacement using a dataset-specific random seed. Sampling is performed once before profile generation, and the resulting user set is shared by all profiling LLMs. Thus, profiles generated for a given user by different LLMs are paired instances with the same source history, enabling controlled model-level comparisons.

\begin{figure*}[t]
\begin{tcolorbox}[
    graystyle, breakable=false,
    title={User Profile Generation Prompt},
    fonttitle=\small\bfseries,
    fontupper=\footnotesize,
    boxsep=2pt,
    left=4pt, right=4pt,
    top=3pt, bottom=3pt,
    before skip=0pt,
    after skip=0pt
]

\textbf{System Role:}
You are a faithful summarizer. Your task is to produce a concise
natural language user profile by summarizing ONLY the observed
evidence in the interaction history below. This is an
evidence-grounded summarization task, NOT a latent preference
inference task; every claim in your generated profile must be
directly traceable to specific items, ratings, or review
statements in the history.

\smallskip
\textbf{User:}
Given USER HISTORY: \texttt{\{interaction\_history\_text\}}

Each interaction is chronologically ordered and includes item
attributes (title, category), the user's explicit rating
(1--5, where 1=strongly dislike and 5=strongly like), and review text.

Generate the profile in valid JSON format with exactly one key:
\texttt{"user\_profile"}.

\smallskip
\textbf{Rules:}
\begin{enumerate}[leftmargin=1.5em, nosep, topsep=2pt]
    \item The value of \texttt{"user\_profile"} should be a concise,
    evidence-grounded profile of around 300--400 words.

    \item Summarize ONLY what is explicitly observed: item categories
    the user interacted with, ratings the user gave, and sentiments
    the user expressed in reviews.

    \item Describe chronological patterns across early, middle, and
    late stages ONLY when the observed evidence clearly supports
    a shift. If no temporal change is evident, state that the user's
    observed behavior remains consistent; do NOT fabricate temporal
    evolution.

    \item Clearly distinguish between positively-rated items
    (rating $\geq 4$) and negatively-rated items (rating $\leq 2$).
    Do NOT describe negatively-rated or criticized items as the
    user's interests.

    \item DO NOT infer latent motivations, psychological traits,
    unstated preferences, or any information not directly present
    in the input.

    \item DO NOT hallucinate items, item details, categories,
    or behavioral patterns not explicitly recorded in the history.

    \item Output valid JSON only, without markdown, explanations,
    or additional text.
\end{enumerate}
\end{tcolorbox}
\caption{Prompt for evidence-grounded user profile generation.}
\label{tab:prompt1}
\end{figure*}

\section{Annotation Details}
\label{sec:ann_details}

\subsection{Annotation Pipeline}

\textsc{FaithProfile} adopts a claim-level human-in-the-loop
annotation pipeline comprising LLM-assisted decomposition,
independent expert verification, adjudication, and
profile-level aggregation. Table~\ref{tab:dataset-composition}
summarizes the resulting dataset.

\begin{table*}[t]
\centering
\caption{Dataset composition of \textsc{FaithProfile} across
binary and graded faithfulness labels.}
\label{tab:dataset-composition}
\small
\setlength{\tabcolsep}{6pt}
\begin{tabular}{lrrrrrrr}
\toprule
& & \multicolumn{2}{c}{\textbf{Binary Label}}
  & \multicolumn{4}{c}{\textbf{Graded Level}} \\
\cmidrule(lr){3-4}
\cmidrule(lr){5-8}
\textbf{Dataset}
& \textbf{Profiles}
& \textbf{Faithful}
& \textbf{Unfaithful}
& \textbf{Fully F.}
& \textbf{Mostly F.}
& \textbf{Partially F.}
& \textbf{Largely U.} \\
\midrule
Amazon Movies\&TV & 181 & 10  & 171 & 10  & 26  & 143 & 2  \\
TripAdvisor       & 436 & 9  & 427 & 9  & 128 & 287 & 12 \\
Yelp2019          & 404 & 11 & 393 & 11 & 91  & 299 & 3  \\
\midrule
\textbf{Total}
& \textbf{1,021}
& \textbf{30}
& \textbf{991}
& \textbf{30}
& \textbf{245}
& \textbf{729}
& \textbf{17} \\

\bottomrule
\end{tabular}
\end{table*}

\noindent\textbf{LLM-Assisted Decomposition.}
Given a profile $\mathbf{P}_u$ and interaction history
$\mathbf{H}_u$, \texttt{GPT-5.4} and \texttt{GLM-5.1}
independently decompose the profile into atomic claims,
retrieve supporting or contradictory evidence, and propose
support judgments and applicable unfaithfulness patterns.

\noindent\textbf{Expert Verification.}
Experts independently verify each claim against the original
profile and full chronological history, revising proposed
claims when necessary. LLM outputs serve only as annotation
aids, with all final judgments made by experts.
Each claim receives one of five support relations:
\begin{itemize}[nosep,leftmargin=*]
    \item \texttt{supported}: directly grounded in the history.
    \item \texttt{unsupported}: introduces unobserved content
    or preferences.
    \item \texttt{contradicted}: conflicts with explicit evidence.
    \item \texttt{overgeneralized}: exaggerates limited evidence
    into a dominant pattern.
    \item \texttt{temporally\_distorted}: misrepresents
    chronological order or preference evolution.
\end{itemize}
Each non-supported claim is mapped to one or more of the
five unfaithfulness patterns.

\noindent\textbf{Adjudication.}
Experts resolve disagreements by revisiting disputed claims
and their underlying evidence. Of 1,260 profiles, 1,021 are
retained after excluding cases with missing, insufficient,
or ambiguous evidence, irrespective of faithfulness labels.
This selection may favor profiles that are easier to adjudicate.

\subsection{Profile-Level Aggregation}

Let $\mathcal{C}_u$ denote the verified claims in
$\mathbf{P}_u$. A profile is faithful only if all claims
are supported:
\begin{equation}
y_u =
\begin{cases}
0, & \text{if all } c\in\mathcal{C}_u \text{ are supported},\\
1, & \text{otherwise}.
\end{cases}
\end{equation}
The pattern vector $\mathbf{z}_u\in\{0,1\}^{5}$ records
whether each unfaithfulness pattern occurs in any claim.

\subsection{Severity and Graded Faithfulness}

Experts assign each unfaithful claim a severity level
during adjudication:
\begin{itemize}[nosep,leftmargin=*]
    \item \textbf{Mild (1).} Minor unsupported details
    or overstatements with little impact on interpretation.
    \item \textbf{Moderate (2).} Unsupported preferences,
    temporal errors, or generalizations affecting part
    of the profile.
    \item \textbf{Severe (3).} Fabricated interests,
    attributes, or trajectories that substantially
    misrepresent observed behavior.
\end{itemize}

Across all five patterns, the penalty $p(c)$ equals the
severity level divided by three for unfaithful claims
and zero for supported claims. We compute graded
faithfulness as
\begin{equation}
g_u = 1 -
\left(
\frac{0.7}{|\mathcal{C}_u|}
\sum_{c\in\mathcal{C}_u}p(c)
+ 0.3\max_{c\in\mathcal{C}_u}p(c)
\right).
\end{equation}
The fixed weights emphasize overall unfaithfulness while
accounting for the most severe claim. We define four levels:
\begin{itemize}[nosep,leftmargin=*]
    \item \texttt{fully\_faithful}: $g_u=1$;
    \item \texttt{mostly\_faithful}: $0.8\leq g_u<1$;
    \item \texttt{partially\_faithful}: $0.5\leq g_u<0.8$;
    \item \texttt{largely\_unfaithful}: $g_u<0.5$.
\end{itemize}

Severity and graded scores are used exclusively for
descriptive analysis and visualization, without affecting
benchmark labels or evaluator comparisons. We release
claim-level severity annotations to support alternative
scoring schemes. Inter-annotator agreement for severity
is unavailable because pre-adjudication decisions were
not retained separately.

\section{User Profile-Guided Recommendation}
\label{sec:profile_rec}

\subsection{User Profile Formulation}
Following~\cite{wang2025lettingo}, we split user $u$'s chronological
history $\mathbf{H}_u^{\mathrm{ori}}=\newline[h_{u,1},\ldots,h_{u,L}]$
into the first $K$ interactions ($\mathbf{h}_u^{\mathrm{long}}$)
and the remaining $L-K$ recent interactions ($\mathbf{h}_u^{\mathrm{short}}$).
A frozen profiling LLM generates a free-form natural language (NL) profile
from the first segment:
\begin{equation}
p_u=f_{\mathrm{LLM}}(\mathbf{h}_u^{\mathrm{long}}).
\end{equation}
We use a broader range of evidence than prior work~\cite{ramos2024transparent,wang2025lettingo}
by combining structured signals (ratings and timestamps) with reviews and
item metadata. Free-form text lets the model describe recurring interests
and shifts in sentiment without imposing a fixed set of profile fields.
The prompt (Appendix~\ref{app:nl-profile-generation}) asks the LLM to
summarize long-term preferences and describe changes only when supported
by the history. We study long histories with extensive reviews, excluding
cold-start, sparse, and implicit-feedback-only settings.

\subsection{LLM-Based Sequential Recommendation}
\label{sec:llm-seq-rec}
\begin{figure}[t]
    \centering
    \includegraphics[width=0.92\linewidth]{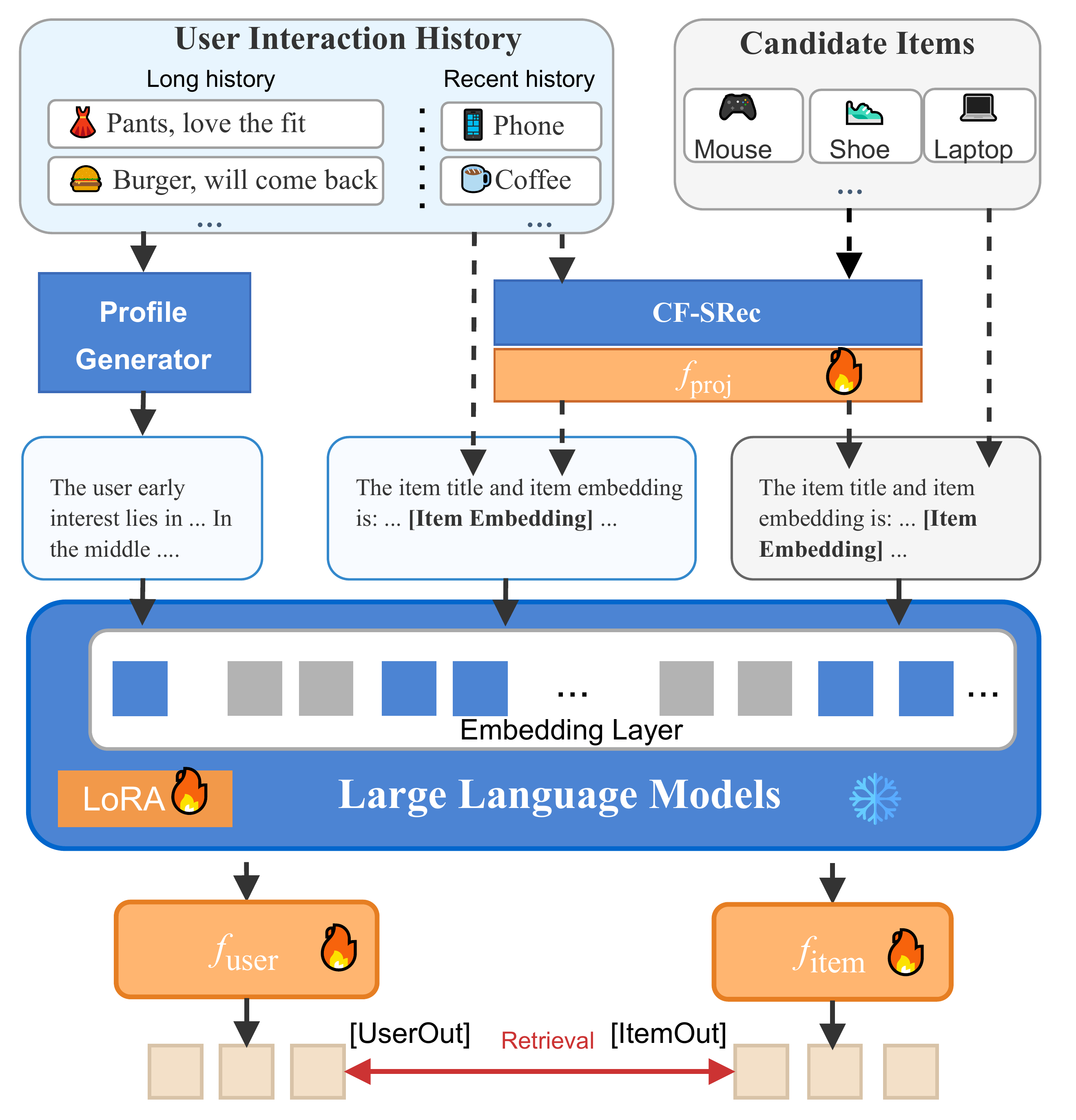}
    \caption{Next-item ranking from a user profile and recent interactions.}
    \label{fig:rec_frm}
\end{figure}

We evaluate profile utility through next-item ranking using NDCG and Recall.
This split lets the recommender access recent interactions directly
while relying on the profile for evidence from earlier interactions.
Figure~\ref{fig:rec_frm} shows the recommender, adapted from~\cite{kim2025lost}.

\noindent\textbf{Prompts and scoring.}
The user prompt $\mathcal P^u_{\mathcal U}$ combines $p_u$ with recent interactions in chronological
order. The item prompt $\mathcal P^i_{\mathcal I}$ describes a single
candidate. For each item in either prompt, we pair its title with a
collaborative embedding from a
pretrained sequential recommender such as SASRec~\cite{kang2018self}
(Table~\ref{tab:prompt_example}).
The recommender LLM (e.g., Llama-3.2-3B-Instruct) encodes users and items
as the final hidden states of the learnable tokens \texttt{[UserOut]} and
\texttt{[ItemOut]}, respectively.
Trainable MLPs project these states
$\mathbf z_u,\mathbf z_i\in\mathbb R^{d_{\mathrm{llm}}}$
into a shared $d_{\mathrm{proj}}$-dimensional space.
Each output token summarizes its prompt, allowing the same candidate
representation to be scored against different users. We rank candidates
by decreasing dot product:
\[
s(u,i)=g_{\mathrm{item}}(\mathbf z_i)^\top g_{\mathrm{user}}(\mathbf z_u).
\]

\begin{table}[t]
\centering
\caption{Example prompts for next-item ranking.}
\footnotesize
\begin{tabular}{@{}p{0.18\linewidth}p{\dimexpr0.82\linewidth-2\tabcolsep\relax}@{}}
\toprule
User $(\mathcal{P}^{u}_{\mathcal{U}})$
&
The user profile is $p_u$, and the user has made a series of purchases recently in the following order: (History Item List: [No.\#  Title: \textcolor{red}{Item Title}, \textcolor{blue}{Item Embedding}]). Based on this sequence of purchases, generate user representation token: \textcolor{green}{[UserOut]}.
\\
\midrule
Item $(\mathcal{P}^{i}_{\mathcal{I}})$
&
The item title and item embedding are as follows: ``Title'': \textcolor{red}{Item Title}, \textcolor{blue}{Item Embedding}, then generate item representation token: \textcolor{green}{[ItemOut]}.
\\
\bottomrule
\end{tabular}
\label{tab:prompt_example}
\end{table}

\noindent\textbf{Training objective.}
For each user $u$, the candidate set $\mathcal C_u$ contains the
ground-truth next item $i_u^+$ and four negatives sampled at random
from the catalog, excluding previously observed items and $i_u^+$
\cite{kim2025lost}. The retrieval loss maximizes the probability of the observed next item
under a softmax over these five candidates:
\begin{equation}
\mathcal L_{\mathrm{Retrieval}}=
-\mathbb E_u\!\left[\log
\frac{e^{s(u,i_u^+)}}{\sum_{k\in\mathcal C_u}e^{s(u,k)}}\right].
\end{equation}
\balance
To transfer sequential information from a frozen, pretrained collaborative
filtering model, we align its user representation $\mathbf o_u$ with
$\mathbf z_u$. The two-layer MLPs $g_{\mathrm{cf}}$ and $g_{\mathrm{user}}$
yield $\mathbf c_u=g_{\mathrm{cf}}(\mathbf o_u)$ and
$\mathbf v_u=g_{\mathrm{user}}(\mathbf z_u)$, respectively:
\begin{equation}
\mathcal L_{\mathrm{Distill}}=
\mathbb E_u\!\left[\|\mathbf c_u-\mathbf v_u\|_2^2\right].
\end{equation}
Alignment alone admits a degenerate solution in which both projection
heads map every user to the same vector. To discourage this collapse,
we penalize proximity between independently sampled users $u$ and $u'$
in both sets of projected representations:
\begin{equation}
\mathcal L_{\mathrm{Uniform}}=
\mathbb E_{u,u'}\!\left[
 e^{-2\|\mathbf c_u-\mathbf c_{u'}\|_2^2}
+e^{-2\|\mathbf v_u-\mathbf v_{u'}\|_2^2}
\right].
\end{equation}
We minimize the unweighted sum
\begin{equation}
\mathcal L=\mathcal L_{\mathrm{Retrieval}}
+\mathcal L_{\mathrm{Distill}}+\mathcal L_{\mathrm{Uniform}}.
\end{equation}

\section{Definition of Causal Invariance}
\label{app:CI}

Formally, Causal Invariance can be defined as,
\begin{definition}[Causal Invariance]
\label{def:invariance}
Under a Structural Causal Model (SCM)~\cite{pearl2009causal}, let $Y$ be an effect variable and $X$ a candidate cause. The causal mechanism $P(Y \mid \mathrm{do}(X))$ is said to be \textbf{causally invariant} if, for any intervention (by the do-calculus $\mathrm{do}(\cdot)$) on a non-causal variable Z, $P(Y \mid \mathrm{do}(X=x), \mathrm{do}(Z=z)) = P(Y \mid \mathrm{do}(X=x))$. 
That is, interventions on variables outside the causal parents of $Y$ do not alter the causal effect of $X$ on $Y$.
\end{definition}

The key idea is to treat temporal structure as a potential causal factor of the generated profile. If temporal order is relevant to a user profile, perturbing the order should change the corresponding profile statement. 
This intuition follows the causal invariance principle~\cite{peters2016causal}, which states that causal relationships remain stable under interventions on variables that are not causally relevant to the relationship. 
Accordingly, we formally define \emph{Causal Factor Faithfulness}.

\begin{definition}[Causal Factor Faithfulness]\label{def:faith}
Let $\mathbf{H}_u$ denote a user’s historical interactions, $A_u$ denote a specific factor (e.g., temporal order) with an original value $a$, and $\mathbf{P}$ denote the generated NL user profile.
An NL user profile is \textbf{causally faithful} to factor $A_u$ if and only if it satisfies the following conditions:

\noindent\textbf{(i) Causal Sensitivity:}
Intervening on $A_u$ with an alternative value $a'$ (while holding the remaining history fixed) leads to a semantic change in the profile when $A_u$ is causally relevant to $\mathbf{P}$:
$$
\mathbf{P}_{A_u \leftarrow a} \neq \mathbf{P}_{A_u \leftarrow a'} \quad \text{when } A_u \text{ is causally relevant}
$$
\textbf{(ii) Causal Invariance:}
Intervening on $A_u$ with $a'$ does not change the profile when $A_u$ is causally irrelevant:
$$
\mathbf{P}_{A_u \leftarrow a} = \mathbf{P}_{A_u \leftarrow a'} \quad \text{when } A_u \text{ is causally irrelevant}
$$
\end{definition}

% A profile is causally faithful \textit{iff} it changes only under interventions on true causal factors.

\section{Implementation Details}
\label{app:bench-implementation-details}

Each baseline verifies a generated profile against the user's interaction
history. We retain each baseline's original scoring procedure and adapt its inputs
to this verification task. We reserve \textsc{FaithProfile} for final evaluation.

\noindent\textbf{Random and score-based baselines.}
\textbf{Random} samples labels uniformly.
\textbf{Perplexity} computes $\mathrm{PPL}(\text{profile}\mid\text{history})$
with \texttt{Vicuna-7B} and an 8{,}192-token context window.
\textbf{MiniCheck} averages sentence scores from \texttt{flan-t5-large}.
\textbf{AlignScore} uses the official \texttt{AlignScore-large} checkpoint
with a \texttt{RoBERTa-large} backbone.
We fix the thresholds for Perplexity, MiniCheck, and AlignScore at
$15$, $0.55$, and $0.60$, respectively.

\noindent\textbf{LLM judges.}
All three judges use \texttt{GPT-4o} at temperature zero without threshold
calibration. \textbf{LLM-as-Evaluator} assigns a binary label using the
definitions of the five unfaithfulness patterns.
\textbf{CoT-Judge} reasons step by step before assigning a label.
\textbf{Step-Judge} decomposes each profile into atomic claims and
checks each against the history. All claim-wise methods flag a profile
as unfaithful if any claim lacks support.

\noindent\textbf{Evaluation.}
We report Cohen's $\kappa$, balanced accuracy, and Macro F1.
Binary detection asks whether a profile is faithful. The separate
fine-grained task asks which of the five patterns (P1--P5) occur in a
profile and includes only methods adapted to predict these categories. MiniCheck and AlignScore return scalar consistency
scores and therefore participate only in binary detection.

\end{document}